\documentclass[11pt,letterpaper]{article}
\usepackage[T1]{fontenc}
\usepackage{lmodern,amsmath,amssymb,amsthm,mathtools,microtype}
\usepackage[margin=1in]{geometry}
\usepackage{xcolor}
\usepackage[backend=biber,style=alphabetic,sorting=nyt,giveninits=true,maxbibnames=99]{biblatex}
\DeclareFieldFormat*{title}{%
  \iffieldundef{doi}
    {\iffieldundef{url}
       {\iffieldundef{eprint}{#1}{\href{https://arxiv.org/abs/\thefield{eprint}}{#1}}}
       {\href{\thefield{url}}{#1}}}
    {\href{https://doi.org/\thefield{doi}}{#1}}}
\AtBeginBibliography{\raggedright}
\usepackage[colorlinks,allcolors=blue!45!black]{hyperref}
\hypersetup{pdftitle={Resolving the NP Hardness of Approximation Factor for the Shortest Vector Problem in Euclidean and All lp Norms, Deterministically}}
\newtheorem{theorem}{Theorem}[section]
\newtheorem{lemma}[theorem]{Lemma}
\newtheorem{corollary}[theorem]{Corollary}
\newtheorem{observation}[theorem]{Observation}
\newtheoremstyle{attributed}{6pt}{6pt}{\itshape}{}{\bfseries}{.}{.5em}
  {\thmname{#1}\thmnumber{ #2}\thmnote{ #3}}
\theoremstyle{attributed}\newtheorem{attributedlemma}[theorem]{Lemma}
\newcommand{\F}{\mathbb F}
\newcommand{\Z}{\mathbb Z}
\newcommand{\jet}{\operatorname{\mathbf{jet}}}
\newcommand{\poly}{\operatorname{poly}}
\newcommand{\NP}{\mathsf{NP}}
\newcommand{\Gap}{\mathrm{GapSVP}}
\newcommand{\vv}[1]{\boldsymbol{#1}}
\newcommand{\mat}[1]{\mathbf{#1}}
\title{Resolving the Hardness of Approximation Factor \\ for the Euclidean Shortest Vector Problem and More}
\author{Isaac M Hair \thanks{\texttt{isaacmhair@gmail.com}} \\ UCSB, UCLA \and Amit Sahai \thanks{\texttt{sahai@cs.ucla.edu}} \\ UCLA}
\date{}
\begin{document}
\maketitle
\thispagestyle{empty}
\begin{abstract}
For each fixed \(0<\varepsilon<1/2\), we show that approximating the Euclidean Shortest
Vector Problem within a factor of \(n^{1/2-\varepsilon}\) is \(\NP\)-hard
under deterministic polynomial-time many-one reductions, where \(n\) is the
dimension of the square integer basis. More generally, for every fixed
\(1\le p\le\infty\), we obtain a factor of
\(n^{\max\{1/p, 1/2\}-\varepsilon}\) for each fixed
\(0<\varepsilon<\max\{1/p, 1/2\}\), under the same reductions.
Assuming \(\NP\not\subseteq\mathsf{coNP}\), these exponents are optimal
up to an arbitrarily small additive constant.

The same reduction gives
deterministic \(\NP\)-hardness of approximating the minimum Hamming distance
of a linear code of block length \(n\) over every field within \(n^{1-\varepsilon}\),
for every fixed \(0<\varepsilon<1\). Already over the binary field,
hardness at a single factor \(n^{1-o(1)}\) would put \(\NP\) in
deterministic subexponential time, so the hardness result is optimal assuming $\mathsf{NP} \not\subseteq \mathsf{DTIME}(\text{SUBEXP})$.
Our reduction also yields an unconditional subexponentially secure witness
encryption scheme for \(\NP\) in the prime-order generic group model. \\ \\

\emph{The main results of this paper were discovered by Codex / ChatGPT 6.2 Astra (Max), in response to a long series of discussions with the authors. This manuscript is a preliminary draft; we have opted to share our result with the community as quickly as possible given the significance of the result, and we will revise the manuscript in the coming weeks. See the end of the introduction for a discussion.}
\end{abstract}

\newpage
\setcounter{page}{1}

\section{Introduction}\label{sec:intro}
A lattice consists of all integral linear combinations of a set of linearly
independent basis vectors. One of the first things one might ask about a lattice
is how close two different lattice points can be. Subtracting one point
from the other turns this into a question about the length of a shortest
nonzero vector. This question has a long history in the geometry of
numbers. It also arises in algorithms for factoring polynomials and
integer programming \cite{lll,kannan}, and its worst-case complexity
plays an important role in lattice-based cryptography \cite{peikert-survey}.

In the \emph{Shortest Vector Problem} (SVP), the input is a basis
of a lattice, and the goal is to find a shortest nonzero lattice vector
in a specified norm. Our reductions produce a nonsingular integer matrix
\(\mat B\in\Z^{n\times n}\) whose columns generate \(\mat B\Z^n\).
For \(1\le p<\infty\) we measure length by
\(\|\vv y\|_p=(\sum_i|y_i|^p)^{1/p}\), and for \(p=\infty\) by
\(\|\vv y\|_\infty=\max_i|y_i|\). We write
\[
 \lambda_{1,p}(\mat B)=
 \min_{\vv z\in\Z^n\setminus\{\vv0\}}\|\mat B\vv z\|_p,\qquad
 \lambda_1(\mat B)=\lambda_{1,2}(\mat B).
\]
We study the decision version of approximating this length. Given the basis
and a positive integer radius \(R\), the promise problem
\(\Gap^{(p)}_\gamma\) asks us to distinguish
\(\lambda_{1,p}(\mat B)\le R\) from \(\lambda_{1,p}(\mat B)>\gamma R\),
where \(\gamma=\gamma(n)\ge1\).

The corresponding question for a linear code is the \emph{Minimum
Distance Problem} (MDC). A parity-check matrix \(\mat H\) with \(n\)
columns over a field \(K\) specifies the code \(C=\ker_K\mat H\) of block
length \(n\). The Hamming distance between two words counts the coordinates
where they differ. Their difference is again a codeword, so the minimum
distance between distinct codewords is the minimum Hamming weight of a
nonzero codeword,
\[
 d(C)=\min_{\vv v\in C\setminus\{\vv0\}}
             |\{i:v_i\ne0\}|,\qquad d(\{\vv0\})=\infty .
\]
Given \(\mat H\) and a positive integer \(R\), the promise problem
\(\mathrm{GapMDC}_\gamma\) asks us to distinguish \(d(C)\le R\) from
\(d(C)>\gamma R\).

\subsection{Hardness of Lattice and Coding Problems}
The two best known lattice problems are the Closest Vector Problem (CVP) and the Shortest Vector Problem, already introduced above. In essence,  CVP can be seen as an inhomogenous version of SVP. Historically, this has made establishing hardness results for CVP significantly easier.

In 1981, van Emde Boas proved \(\NP\)-hardness for the Euclidean
closest vector problem (CVP), but he was only able to show that the shortest vector in the \emph{infinity} norm is \(\NP\)-hard.
He left the complexity of Euclidean SVP open \cite{veb}.
Even for exact
Euclidean SVP, 16 years elapsed before Ajtai's breakthrough STOC 1998 result
proving hardness under randomized reductions (first circulated in
1997) \cite{ajtai}. Deterministic hardness for exact Euclidean
SVP took 45 years \cite{wan}.

In 1993, Arora, Babai, Stern and Sweedyk
used probabilistically checkable proofs (PCPs) to prove hardness of
approximation for CVP in all \(\ell_p\) norms, including \(\NP\)-hardness
for every constant factor. They also proved hardness for growing
factors for CVP and for SVP in \(\ell_\infty\) under a
quasipolynomial-time hardness assumption \cite{abss}.

The hardness reductions for SVP lagged behind. In 1997, Cai and Nerurkar obtained an inverse-polynomial
gap above one for Euclidean SVP under randomized reductions \cite{cn}.
A year later, Micciancio reached every
fixed factor below \(2^{1/p}\) for finite \(p\), including \(\sqrt 2\) as the limiting
Euclidean factor \cite{mic}. Early improvements for large finite \(p\)
came from Khot and from Khot and Vishnoi \cite{khot-high,kv}.
In 2004, 11 years after the CVP result of~\cite{abss}, Khot obtained hardness for
every constant Euclidean factor under randomized reductions
\cite{khot}. Regev and Rosen used
embeddings between normed spaces to transfer Euclidean hardness to
other norms, including \(\ell_1\) \cite{rr}.

\paragraph{Reductions via Locally Dense Lattices.}
One route from CVP to SVP builds a lattice with many points close to a
chosen auxiliary target, even though the shortest nonzero lattice
vector is longer than this distance. Such a \emph{locally dense
lattice} helps turn proximity to a target into the existence of a short
nonzero vector. Constructing the lattice and a suitable target
deterministically was a longstanding obstacle. Micciancio obtained
randomized reductions with no false positives \cite{mic-2012}.
Bennett and Peikert gave a construction using Reed--Solomon codes
\cite{bp}. Wan constructed the needed gadget deterministically and
proved hardness for each fixed gap below \(2^{1/p}\) in finite norms
\cite{wan}. His subsequent work, in 2026, gives deterministic polynomial-time
hardness for every constant factor in the Euclidean norm and, more
generally, in every finite \(\ell_p\) norm with fixed
polynomial-time computable \(p\) \cite[Thms.~1.2--1.3]{wan-constant},
33 years after the corresponding CVP result.

\paragraph{Growing Approximation Factors.}
In 1998, Dinur, Kindler and Safra obtained deterministic
\(\NP\)-hardness for CVP at an almost-polynomial factor, with
Dinur, Kindler, Raz and Safra ultimately obtaining a factor
\(n^{c/\log\log n}\) for an absolute \(c>0\) \cite{dkrs}.
In 1999, Dinur achieved
a gap of this form for SVP in \(\ell_\infty\) \cite{dinur-infty}.
In 2007, nine years after the CVP result of~\cite{dkrs}, Haviv and Regev
used tensor products to reach a hardness factor of \(2^{(\log n)^{1-\eta}}\) for SVP for each fixed
\(0<\eta<1\) in finite \(\ell_p\) norms under randomized
quasipolynomial-time reductions, and a gap of the form
\(n^{c/\log\log n}\) under randomized subexponential-time reductions
\cite{hr}.

\paragraph{Direct Deterministic Reductions.}
In 2025, 27 years after the initial almost-polynomial CVP result of~\cite{dkrs},
we reduced directly from a PCP of low soundness error
\cite{dfkrs,hm} to obtain deterministic \(\NP\)-hardness of SVP within
\(2^{(\log n)^{1-\eta}}\) for fixed \(p>2\) and \(0<\eta<1\)
\cite[Corollary~1.4]{hs}. Independently, Hecht and Safra obtained
a factor \(\sqrt 2-o(1)\) for every \(p>2\), assuming satisfiability
on \(v\) variables cannot be decided deterministically in time
\(2^{O(v^{2/3}\log v)}\) for formulas of clause width three.
They also obtained growing factors for sufficiently large \(p\)
under quasipolynomial- and subexponential-time hardness assumptions
\cite[Thm.~1.2]{hecht}. We subsequently introduced a new type of tensor product to obtain a deterministic gap of
\(2^{(\log n)^{1-o(1)}}\) in every finite norm including the Euclidean norm, assuming
\(\NP\not\subseteq\bigcap_{\delta>0}\mathsf{DTIME}(\exp(s^\delta))\)
for input length \(s\) \cite{hsfinite}.

In 2019, Mukhopadhyay obtained a polynomial factor for CVP and
for SVP in \(\ell_\infty\) under the
Projection Games Conjecture \cite{muk}. In 2026, OpenAI obtained breakthrough
polynomial-factor hardness for Euclidean CVP \cite[Chap.~7]{openai}, which was soon improved to the optimal $n^{1/2 - \varepsilon}$ factor by Song~\cite{song}.
Shortly after the OpenAI result, we obtained polynomial-factor  hardness for SVP in all $\ell_p$ norms for $p>2$ via deterministic polynomial-time
reductions \cite{hspoly}, notably not achieving any result for the Euclidean norm.

\paragraph{Summary for GapSVP.} Under deterministic
polynomial-time reductions, the preceding results give the following bounds.

\begin{theorem}[Prior deterministic SVP hardness {\cite{wan-constant,hspoly}}]\label{th:previous-svp}
On lattices of rank \(n\), approximating the Shortest Vector Problem in
the following norms and factors is \(\NP\)-hard under deterministic
polynomial-time many-one reductions.
\begin{itemize}
\item For each fixed efficiently computable \(1\le p<\infty\), the
factor can be any constant \(\gamma>1\).
\item For each fixed \(2<p<\infty\), the factor can be \(n^\beta\) for
any fixed \(0<\beta<\min\{(p-2)/(4p),1/8\}\). For \(p=\infty\), it
can be \(n^\beta\) for any fixed \(0<\beta<1/8\).
\end{itemize}
\end{theorem}

\paragraph{The Minimum Distance Problem.}
The corresponding \(\NP\)-hardness question for binary linear codes also remained open
for nearly twenty years. In 1978, Berlekamp, McEliece and van Tilborg
proved that deciding whether a code contains a word of weight
\emph{exactly} \(R\) is \(\NP\)-complete. They asked what happens when
one asks for a nonzero word of weight \emph{at most} \(R\)
\cite{bmt-coding}. McCormick, and subsequently Coleman and Pothen,
studied the related problem of finding a sparsest nonzero vector in a
real nullspace \cite{mccormick,cp-nullspace}. Vardy settled the binary
question in 1997 by proving exact MDC \(\NP\)-complete
\cite{vardy-distance}.

Dumer, Micciancio and Sudan obtained hardness of approximation over
every fixed finite field in 1999 \cite{dms-distance}. They used a code
with many codewords in a ball whose radius is smaller than its minimum
distance, and their reduction was randomized. In 2009, Cheng and Wan
made the construction deterministic \cite{cw-distance}. Austrin and
Khot gave a direct deterministic reduction from SAT using tensor codes
\cite{ak-distance}, and Micciancio simplified the construction of
locally dense binary codes \cite{mic-dense-codes}. More recently,
Bhattiprolu and Lee obtained hardness over the reals by a randomized
reduction, and Bhattiprolu, Guruswami and Ren gave a deterministic
proof over fixed finite fields that bypasses the PCP theorem
\cite{bl-real,bgr-finite,bglr-distance}. When the distance threshold is
the parameter, constant-factor hardness over every fixed finite field is
also known under randomized and deterministic fixed-parameter reductions
\cite{bcgr-distance,gr-codes,hllo}. The following bounds distinguish
the cost of obtaining a growing gap from that of obtaining a constant.

\begin{theorem}[Prior MDC hardness {\cite{dms-distance,cw-distance,bglr-distance}}]\label{th:previous-mdc}
For codes of block length \(n\) over every fixed finite field,
\(\mathrm{GapMDC}_\gamma\) is \(\NP\)-hard under deterministic
polynomial-time reductions for each constant \(\gamma>1\). For each
fixed \(0<\eta<1\), a deterministic quasipolynomial-time reduction
gives the factor \(2^{(\log n)^{1-\eta}}\). Over \(\mathbb R\), the
same factors were known under randomized reductions with the respective
running times.
\end{theorem}

\subsection{Our Results}
We obtain a polynomial hardness factor for Euclidean SVP under a
deterministic polynomial-time reduction. In fact, its exponent can be
made arbitrarily close to \(1/2\). We emphasize that our techniques are very different from OpenAI's approach to the Closest Vector Problem~\cite[Chap.~7]{openai} and the approach in Song's subsequent work~\cite{song}.

\begin{theorem}[Euclidean Norm]\label{th:main}
For every fixed \(0<\varepsilon<1/2\), given a square integer lattice
basis \(\mat B\) of dimension \(n\) and a positive integer \(R\), it is
\(\NP\)-hard under deterministic polynomial-time many-one reductions to
distinguish \(\lambda_1(\mat B)\le R\) from
\(\lambda_1(\mat B)>n^{1/2-\varepsilon}R\).
\end{theorem}

Section~\ref{sec:warmup} gives a warm-up quasipolynomial-time reduction that
already explains how to read a satisfying assignment from a short
lattice vector, illustrating most of the main ideas underlying our reduction. Section~\ref{sec:polynomials} proves that the assignment
can still be recovered if a few of the polynomial comparisons fail.
Sections~\ref{sec:subspaces} and~\ref{sec:alphabet} use that allowance
to replace the warm-up construction with one that only incurs a polynomial blow-up, and Section~\ref{sec:parameters}
chooses the parameters and proves Theorem~\ref{th:main}. A modification
of the same basis gives the following result in Section~\ref{sec:allnorms}.

\begin{theorem}[All \(\ell_p\) Norms]\label{th:allnorms}
For every fixed \(1\le p\le\infty\) and
\(0<\varepsilon<\max\{1/p, 1/2\}\), given a square integer lattice
basis \(\mat B\) of dimension \(n\) and a positive integer \(R\), it is
\(\NP\)-hard under deterministic polynomial-time many-one reductions to
distinguish \(\lambda_{1,p}(\mat B)\le R\) from
\(\lambda_{1,p}(\mat B)>n^{\max\{1/p, 1/2\}-\varepsilon}R\). Here
\(1/\infty=0\).
\end{theorem}

Known certificates for NO instances explain the exponent in these
theorems. Following the interactive protocols of Goldreich and Goldwasser
\cite{goldreich-goldwasser}, Aharonov and Regev put Euclidean GapSVP in
\(\NP\cap\mathsf{coNP}\) at a factor \(C\sqrt n\) for an absolute
constant \(C\) \cite{ar}. For \(1\le p<2\) we use
\[
          \|\vv y\|_2\le\|\vv y\|_p
                \le n^{1/p-1/2}\|\vv y\|_2 .
\]
The first inequality is monotonicity of the unnormalized \(\ell_p\)
norms. The second follows by applying H\"older's inequality to
\(\sum_i |y_i|^p\cdot1\), with conjugate exponents \(2/p\) and
\(2/(2-p)\) \cite{holder,hspoly}. Thus the same basis and radius take
a YES instance to a Euclidean YES instance, and a NO instance at factor
\(C n^{1/p}\) to a Euclidean NO instance at factor \(C\sqrt n\).
Peikert gives certificates at factor \(C_p\sqrt n\) for fixed
efficiently computable \(2<p<\infty\), and \(C\sqrt{n\log n}\) at
\(p=\infty\) \cite{peikert}.\footnote{For an arbitrary fixed real
\(2<p<\infty\), a rational \(q>p\) gives
\(\|\vv y\|_q\le\|\vv y\|_p\le n^{1/p-1/q}\|\vv y\|_q\). The
certificate for \(q\) costs an extra factor \(n^{1/p-1/q}\), whose
exponent can be made arbitrarily small.}

\begin{corollary}\label{cor:optimal}
Assume \(\NP\not\subseteq\mathsf{coNP}\). For any fixed
\(1\le p\le\infty\) and \(\eta>0\), approximating the Shortest Vector
Problem on square integer bases of dimension \(n\) within
\(n^{\max\{1/p, 1/2\}+\eta}\) cannot be \(\NP\)-hard under deterministic
polynomial-time many-one reductions.
\end{corollary}
Indeed, \(n^\eta\) eventually absorbs the constants and, at infinity,
the factor \(\sqrt{\log n}\). A hardness reduction at the stated gap
would therefore supply \(\mathsf{coNP}\) certificates for \(\NP\).

\paragraph{Hardness of the Minimum Distance Problem.}
The core of the Euclidean SVP result is to produce a lattice with a gap in the number of nonzero entries in any reasonably short lattice vector. For a codeword this count is already its Hamming weight.
Section~\ref{sec:mdc} formalizes this connection, giving the following consequence of Theorem~\ref{th:main}.

\begin{theorem}[Minimum Distance over Every Field]\label{th:mdc}
For every fixed \(0<\varepsilon<1\) and every field \(K\),
\(\mathrm{GapMDC}_{n^{1-\varepsilon}}\) for linear codes of block length
\(n\) over \(K\) is \(\NP\)-hard under deterministic polynomial-time
many-one reductions. On a \(3\)-SAT instance the reduction writes one
integer parity-check matrix and one distance threshold for all fields,
interpreting the entries by the canonical map \(\Z\to K\). Given a
satisfying assignment, one can construct a witnessing codeword in
polynomial time.
\end{theorem}

The hardness exponent in Theorem~\ref{th:mdc} is optimal in the following
sense. The theorem fixes \(\varepsilon\) before choosing the reduction.
Suppose a \emph{single} polynomial-time reduction gave a gap
\(\gamma(n)=n^{1-o(1)}\), even just for binary codes. If \(\gamma R\ge n\),
the NO case is possible only for the zero code, which we can recognize by
computing a rank. Otherwise \(R<n/\gamma=n^{o(1)}\). We can try every
set of at most \(R\) coordinates, set all other coordinates to zero, and
solve the remaining homogeneous linear system. A nonzero solution gives
a word of weight at most \(R\). This takes \(2^{n^{o(1)}}\) time, so
running it after the reduction would decide \(3\)-SAT in deterministic
subexponential time. Section~\ref{sec:mdc-limit} gives the details.

\begin{observation}\label{obs:mdc-optimal}
Assume \(\NP\not\subseteq\bigcap_{\delta>0}
\mathsf{DTIME}(2^{s^\delta})\), where \(s\) is the input length.
Then no single factor \(\gamma(n)=n^{1-o(1)}\) gives \(\NP\)-hardness
under deterministic polynomial-time many-one reductions for the Minimum
Distance Problem over a field with polynomial-time rank computation, in
particular over the binary field.
\end{observation}

\paragraph{Implications for Witness Encryption.}
Suppose we want to encrypt a bit to a public \(3\)-SAT formula before
we know whether anyone can satisfy it. In \emph{witness encryption},
anyone who later finds a satisfying assignment can use it to decrypt.
If the formula is unsatisfiable, encryptions of zero and one must be
indistinguishable. The same definition applies to any \(\NP\) statement
and a witness for it. Garg, Gentry, Sahai and Waters introduced witness
encryption and proposed a construction using multilinear maps
\cite{ggsw-we}. Gentry, Lewko and Waters subsequently gave a construction
from instance-independent multilinear-map assumptions \cite{glw-we}.

Barta, Ishai, Ostrovsky and Wu asked how far one could get with the
ordinary operations of a cyclic group of prime order \cite{biow-we}.
In the \emph{generic group model} the elements have uniformly random
distinct encodings. Given encodings of \(g^a\) and \(g^b\), anyone can
ask the group oracle for the encoding of \(g^{a+b}\), take inverses,
and compare encodings for equality \cite{shoup-generic}. Thus a
recipient who knows the coefficients of a linear relation can test it
using just the encoded group elements. Barta et al.\ showed how a short
codeword obtained from a witness supplies such a relation, while a
large minimum distance on false statements lets them prove security
\cite[Hyp.~5.12 and Cor.~5.17]{biow-we}.

Jin applied this approach to circuits of size polylogarithmic in the
security parameter \cite{jin-we}. We used a different
reduction, based on matrix rank, to obtain security against
quasipolynomially many generic group queries in~\cite{hs-witness}.
Theorem~\ref{th:mdc} supplies the code gap that Barta et al.\ require,
even over primes of bit length comparable to the input formula. This
gives the following bound (Section~\ref{sec:mdc-we}). Distinguishing
advantage is the absolute difference between the probabilities of
outputting one on encryptions of the two bits.

\begin{corollary}[Subexponentially Secure Witness Encryption]\label{cor:mdc-we}
There is unconditional witness encryption for \(\NP\) in the
classical prime-order generic group model. For a \(3\)-SAT instance
of bit length \(s\), encryption and decryption given a witness take
polynomial time. For all sufficiently large \(s\), the correctness error
is at most \(2^{-s}\), and on a NO instance every generic adversary
making at most \(2^s\) group queries has distinguishing advantage at most \(2^{-s}\).
\end{corollary}

\section*{Acknowledgements and AI Use Methodology}
\begin{flushleft}
\renewcommand{\arraystretch}{1.3}
\begin{tabular}{@{}l@{\qquad}c@{}}
\textbf{Activity} & \textbf{AI used} \\
Asking the research question & [No] \\
Coming up with the approach & [Yes] \\
Proof development & [Yes] \\
Writing and exposition & [Yes] \\
Checking for bugs & [Yes] \\
Other supporting tasks & [Yes] \\
\end{tabular}
\end{flushleft}

The results in this paper represent the culmination of about 2 years of investigation~\cite{hs,hsfinite,hs-witness,hspoly} by the authors into Witness Encryption and the Shortest Vector Problem, including most notably an intense effort using the best available public AI tools immediately after the breakthrough OpenAI result for CVP~\cite[Chap.~7]{openai} released on August 1, 2026. None of those attempts were successful at obtaining polynomial factor  hardness of approximation for SVP in the Euclidean norm. Very recently, after several investigations, both related (e.g. the Witness Encryption scheme of~\cite{hs-witness}) and unrelated
(e.g. trying to understand proofs of $\mathsf{VNP} \neq \mathsf{VP}$~\cite{vp1,vp2} and refutations of ETH~\cite{eth1,eth2}),
with ChatGPT 6.2 Astra, we returned to our Euclidean SVP investigations, and to our delight and surprise, this effort eventually resulted in the success reported here. While it is possible that our ideas (especially from~\cite{hs}), guidance, and encouragements were useful, \textbf{we  emphasize that all breakthrough ideas that enabled this result were entirely produced by ChatGPT 6.2 Astra}, on Max effort within Codex, using harness components built in part for the UCLA Moonshot effort. We also used ChatGPT 6.2 Astra with the same harness components to help simplify and understand the proof, and ChatGPT 6.2 Astra helped prove the hardness results for SVP in all $\ell_p$ norms and for MDC over all fields. 

Of course, the human authors take full responsibility for this paper and its contents. If any reader is aware of references that should be added, please contact us and we will update the manuscript. This manuscript is a preliminary draft; due to the significance of our result, we have opted to share it with the community as quickly as possible. The authors will revise the manuscript in the coming weeks after improving the exposition.

This research was supported in part by a Laude Moonshot seed award, a Simons Investigator Award, a DARPA expMath award, NSF grant 2333935, BSF grant 2022370, a Xerox Faculty Research Award, a Google Faculty Research Award, an Okawa Foundation Research Grant, and the Symantec Chair of Computer Science. We also thank Tibo for the reset.

\section{Warm-Up: A Deterministic Quasipolynomial Time Reduction}\label{sec:warmup}
In this section, we give a deterministic quasipolynomial-time reduction from \(3\)-SAT
to Euclidean SVP with gap \(2^{(\log_2 n)^{1/3}}\). The reduction highlights most of the main technical ideas underlying our polynomial-time, polynomial-factor hardness result. At the end of the section, we sketch the modifications required to achieve Theorems~\ref{th:main}~and~\ref{th:allnorms}.

\subsection{Encoding a Satisfying Assignment}\label{sec:warm-encoding}
Suppose our input is a \(3\)-CNF formula of bit length \(s\). The
reduction knows the clauses, but it has to write down the same lattice
before anyone tells it which bits to assign to the variables. What we
can specify in advance is a collection of polynomial identities. A
satisfying assignment will supply polynomials for which the identities
hold, and later we will use the identities to read an assignment back.

We give the variables distinct indices of \(m=\lceil\log_2(s+2)\rceil\)
bits. A Boolean assignment is a function on these indices, with
arbitrary bits at unused indices. Interpolation in one coordinate at a
time extends it to a polynomial \(A\) over a prime field, of degree at
most one in each variable. This is the multilinear extension used in
arithmetization \cite{bfl}. To describe one clause we need three indices,
so our polynomials have \(d=3m\) variables \(\vv Y\), in three blocks.
We use a copy \(A_j\) of \(A\) on block \(j\). In particular, the answer
for the first variable cannot depend on the other two variables in
its clause. A repeated literal fills an unused clause position, and an
empty clause gives a fixed NO instance.

For example, the polynomial that selects the two-bit index \(01\) is
\((1-Y_1)Y_2\). It is one at \(01\) and zero at the other three
indices. In general the selector \(I_u\) for \(u\) has one factor
\(Y_i\) for each one in \(u\) and one factor \(1-Y_i\) for each
zero. If the bit assigned to index \(u\) is \(a(u)\), then
\(A(\vv Y)=\sum_u a(u)I_u(\vv Y)\). The reduction can write down
each \(I_u\) from the index alone. It is the coefficients \(a(u)\)
that are supplied by a satisfying assignment.

There are eleven tests on the binary indices. The first requires
\(A_1(A_1-1)=0\). Two more require \(A_1=A_j\) when the first and
\(j\)-th indices agree, for \(j=2,3\). For each of the eight possible
sign patterns, the formula specifies a zero-one function indicating
which triples occur as clauses with those signs. Its multilinear
extension is a known polynomial. Multiplying it by the three indicators
that the literals are false gives a polynomial that should vanish. For
a positive literal the indicator is \(1-A_j\), and for a negative
literal it is \(A_j\).

These eleven expressions need only vanish at binary indices. We would
like to test at many more points, since two different polynomials can
agree at both zero and one. For each expression \(F\) we therefore ask
for auxiliary polynomials \(U_{F,i}\) satisfying the identity
\begin{equation}\label{eq:warmdivision}
  F(\vv Y)=\sum_{i=1}^d g(Y_i)U_{F,i}(\vv Y),
        \qquad g(t)=t(t-1).
\end{equation}
At every binary index the right side is zero. Conversely, if a satisfying
assignment makes \(F\) vanish there, successive division by
\(g(Y_1),\ldots,g(Y_d)\) leaves a multilinear remainder that is zero on
the Boolean cube, hence identically zero \cite[Thm.~1.1]{alon}.
Each \(F\), and each quotient, has degree at most two in each variable.
Altogether we have three assignment polynomials and \(11d\) quotients.

\paragraph{An Example.}
Consider the formula consisting of the clause \(x_0\lor x_1\lor x_1\).
For this example we take \(m=1\), since one bit indexes both variables.
The assignment
\((x_0,x_1)=(0,1)\) gives \(A(t)=t\). Writing \(u,v,w\) for the three
indices, the selector for this all-positive clause is \((1-u)vw\),
which is one just at \((0,1,1)\) on the Boolean cube. Thus its test is
\[
 F(u,v,w)=(1-u)vw(1-u)(1-v)(1-w)=(1-u)^2 g(v)g(w).
\]
One possible quotient for \(g(v)\) is \((1-u)^2g(w)\), with the
other two quotients zero. The identity holds at every evaluation
point. For the all-zero assignment, however, \(F(0,1,1)=1\);
every possible right side of \eqref{eq:warmdivision} is zero there.
The selector was the same in both cases. Only the proposed assignment
and its quotients changed.

There is a reason we asked for the quotient. Even for the satisfying
assignment, \(F(0,2,2)=4\) in an odd prime field. A check that required
\(F\) to vanish at this extra point would reject. Checking
\(F=(1-u)^2g(v)g(w)\) succeeds there, and still enforces the clause when
we evaluate at its binary indices.

\subsection{From Polynomial Restrictions to an Integer Lattice}\label{sec:tables}
In the example, the assignment polynomials are \(u,v,w\). On the plane
\(w=c\) their values are \((u,v,c)\). On its line \(v=b\) they become
\((u,b,c)\), and at the point \(u=a\) they become \((a,b,c)\). The
same substitutions restrict the quotient \((1-u)^2g(w)\) first to
\((1-u)^2g(c)\) and finally to \((1-a)^2g(c)\). Thus a choice at a
plane supplies an entire polynomial on each of its lines, and a choice
at a line supplies a value at each point on it.

Here is how these choices become lattice coordinates. For each point,
coordinate line, and coordinate plane we make a table with one entry
for every possible tuple of restricted polynomials. For instance, at
\((a,b,c)\) our assignment chooses the entry whose first three
components are \((a,b,c)\). Its quotient for \(g(v)\) in the clause
test is \((1-a)^2g(c)\), and the other identities supply the remaining
components. We put a one in this entry and zeros in the other entries.
We call the tuple indexing an entry its \emph{label}, as in Label Cover
\cite[Def.~1.1]{mr-projections}. A general vector can put arbitrary
signed integers in these same entries.

Suppose \(W\) is a line in a plane \(V\), or a point on a line \(V\).
For every possible answer \(\rho\) on \(W\), we impose the equation
\begin{equation}\label{eq:warmhist}
                 z_{W,\rho}=\sum_{\sigma:\,\sigma|_W=\rho}z_{V,\sigma}.
\end{equation}
For example, \(u\) and \(u+v\) both restrict to \(u\) on the line
\(v=0\). If two plane tuples differ only in this component and have
weights \(3\) and \(-2\), their contribution to the same line entry
is one. This is the weighted projection in the super-assignment
of Dinur, Kindler, Raz and Safra \cite[Defs.~1--4]{dkrs}. Hecht and
Safra use related checks comparing two planes at a common point
\cite[Sect.~4.2]{hecht}.

At a point, any proposed tuple that fails one of the eleven identities
has its entry set to zero. On a line or plane we do the same if an
assignment component varies outside its prescribed block. These are
linear equations on the integer entries. For example, the reduction
can multiply the proposed values in a clause test before it writes
the equation setting a forbidden entry to zero.

Let \(\mat H\) be the integer matrix of these equations, with one
column per entry. Write \(\tau\) for the number of tables and \(n\)
for their total number of entries. The vector supplied by a satisfying
assignment has \(\tau\) ones and lies in \(\ker\mat H\). To obtain a
square basis we use
\[
           \mat B=\mat I_n+(4n+1)\mat H^{\mathsf T}\mat H .
\]
This positive definite matrix fixes every vector in \(\ker\mat H\).
If \(\mat H\vv z\ne0\) for an integer \(\vv z\), the vector
\(\mat H^{\mathsf T}\mat H\vv z\) is a nonzero integer vector, and
its inner product with \(\vv z\) is \(\|\mat H\vv z\|_2^2>0\).
Expanding the square gives \(\|\mat B\vv z\|_2\ge 4n+1\).
The YES length is therefore at most \(\sqrt\tau\), and any lattice
vector of length at most \(2\tau\) must itself solve the equations.

\subsection{Comparing Integer Weights Modulo Two}\label{sec:odd}
In our example, \((0,1)\) and \((1,0)\) both satisfy the clause.
The difference of their vectors is nonzero, even though its entries
sum to zero in every table. More generally, equation~\eqref{eq:warmhist}
can cancel positive and negative entries. We need to keep enough
information to follow at least one label through these equations.

Suppose \(\vv z\) is a nonzero integer solution of length at most
\(2\tau\). Dividing the whole vector by the largest power of two
common to its entries leaves an integer solution with at least one
odd entry. In each table \(V\), let \(S_V\) be the labels of the odd
entries. A label \(\rho\) belongs to \(S_W\) exactly when an odd number
of labels in \(S_V\) restrict to \(\rho\). In particular, if just one
does, it survives and we can follow the match in either direction.
Three such labels also survive as one but leave us unable to tell
which one to follow. It is the weights we reduce modulo two. The
polynomials indexing the entries still have all their coefficients.
Since each marked entry contributes at least one to squared length,
\(\sum_V|S_V|\le4\tau^2\).

The order of these operations matters. For instance,
\((2,2,4)\) would give no marks if we reduced its entries immediately.
After division it becomes \((1,1,2)\), so its first two entries are
marked. Ordinary support also loses information here. If two entries
project to the same answer, weights \(1,-1\) cancel and weights
\(1,2\) give an odd sum, though both pairs have exactly the same
nonzero positions.

\paragraph{Ordinary Evaluations Fail.}
Suppose first that the evaluation points are just the elements of
\(\F_Q\). On one plane with free variables \(u,v\), the following
four choices for an auxiliary component give a short vector for
\emph{every} formula. All other components are zero. For each
\(c\in\F_Q\), the choices and their weights are
\[
        \begin{array}{c|rrrr}
           \text{polynomial}& c & u+v+c & u+c & v+c\\ \hline
           \text{weight} & 1 & 1 & -1 & -1 .
        \end{array}
\]
On any line \(v=a\), the constants \(c\) and \(a+c\) range over the
same set. So do \(u+c\) and \(u+a+c\). Every sum received by that
line is zero. The same holds on each line \(u=a\), so all the other
tables can be zero. This vector has length \(2\sqrt Q\), already
smaller than the YES length for large \(d\). Enlarging \(Q\) would
give precisely the same example over the larger field.

\paragraph{Evaluations That Distinguish Most of the Labels.}
We replace the field element \(a\) by the polynomial \((T-a)^r\),
where \(T\) is an indeterminate. We use \(r=16d\) and the first prime
\(2^d<Q<2^{d+1}\), which exists by Bertrand's postulate
\cite{erdos} and can be found by trial division. The \(Q\) nodes
\(\mathcal U=\{(T-a)^r:a\in\F_Q\}\) are distinct for large \(d\)
since their coefficients of \(T^{r-1}\) are \(-ra\). Coordinates of
comparison points now range over \(\mathcal U\). On a slice with
\(j\in\{0,1,2\}\) free coordinates, we allow degree at most two in each
free variable and at most \(2r(d-j)\) in \(T\). This includes every
restriction of the satisfying tuple and makes every table finite.

To see what is gained, suppose one component on a line is
\(f_0(T)+Yf_1(T)\). Its value at the \(a\)-th node is
\[
                         f_0(T)+(T-a)^rf_1(T).
\]
It gives the first \(r\) coefficients of \(f_0\) in powers of \(T-a\).
If two labels have the same \(f_0\), we can subtract it, divide by
\((T-a)^r\), and read the same information about \(f_1\). In general
we apply this argument to the first coefficient where two labels
differ. Even this substitution can give a collision. For example,
when \(r=2\), \(Y\) and \(T^2\) agree at \(a=0\). What matters is
the fraction of a given set of labels that collides at a typical node.

Counting pairs would give the wrong scale for this purpose. If ten
labels all give the same answer, we lose ten possible matches but
see forty-five colliding pairs. It is enough to count the drop in the
number of distinct answers, which in this example is nine. In general
a group of \(v\ge2\) labels with one common answer accounts for
\(v-1\) lost answers and only \(v\le2(v-1)\) ambiguous labels.

There is one subtlety in applying this count to a whole polynomial.
Suppose fifty labels have the same constant coefficient and differ
in their coefficients of \(Y\). All fifty give the same first \(r\)
coefficients at the node, but subtracting their common constant term
lets us distinguish them at the next step. We therefore group the
labels that agree up to each power of \(Y\). When two possible next
coefficients collide, we count how many labels continue with each of
them. This is the reason for keeping track of multiplicities in
Lemma~\ref{th:fold}.

The derivative bound of Kalev and Ta-Shma \cite{kt}, applied in
Lemmas~\ref{th:jet} and~\ref{th:fold}, gives the following estimate.
For any set of at most \(Q^{3d}\) labels on a line or plane and any
one of its free directions, at most a \(\mu=d^{-20}\) fraction in
expectation collide when we fix that coordinate at a uniform node.
Indeed, at a given power of \(Y\), the coefficients of the tuple fit
in disjoint groups of powers of \(T\) in one polynomial of degree
\(O(d^3)\). The bound of Lemma~\ref{th:fold} is then
\(O(d^4Q^{-3/4})\), which is smaller than \(\mu\) for large \(d\).
The size bound holds even if all the marked entries are in one table,
since \(\tau=Q^d+dQ^{d-1}+\binom d2Q^{d-2}\le2Q^d\) and
\(4\tau^2\le Q^{3d}\). The reduction writes down every node. It is
only in analyzing a fixed vector that we average over \(a\).

\subsection{From One Marked Label to an Assignment}\label{sec:warm-path}
A uniquely matched point label on a line determines a marked polynomial
on that line. If its value at the other endpoint also occurs only once,
we can follow it to that point. We would like to choose one marked label
at one starting point and use such moves to assign a value to almost
every other point.

\paragraph{Choosing Where to Start.}
Let \(k=\max_V|S_V|>0\). Even if the largest set is on a plane, fixing
two coordinates takes it to a point and loses at most \(2\mu k\) matches
on average. Some point therefore has at least \((1-2\mu)k\) choices.
Through a point with \(h\) choices, every line has at least \(h\)
choices by \eqref{eq:warmhist}. Moving to a uniform point on that
line loses at most \(\mu k\) on average. After resampling all \(d\)
coordinates, the resulting point is uniform. Its mean number of marked
labels is at least \((1-(d+2)\mu)k\).

\paragraph{Using Planes.}
Starting at \(\vv w\), we replace its coordinates by those of a
destination \(\vv x\) in order \(1,\ldots,d\). Each move uses two
matches, up to a line and down to a point. To obtain a single
polynomial for a line in direction \(i\), we could instead change
coordinate \(i\) last. The first \(d-1\) moves would then be identical
for all destinations on that line. We need these two orders to give
the same answer most of the time.

Two adjacent moves take \((a,b)\) to \((a',b')\) through either
\((a',b)\) or \((a,b')\), with all other coordinates fixed. A plane
label restricts to a polynomial on each side of this rectangle. When
all four side restrictions and their eight endpoint restrictions have
unique matches, both routes give its value at the opposite corner.
For uniform start and destination, each side is uniform in its direction
and each corner is uniform on that side. These twelve restrictions
and the two matches needed to reach the plane from the starting corner
together lose \(O(\mu k)\) choices in expectation. A failed match
eliminates at most one original label along any path, since the earlier
matches are one-to-one. Moving direction \(i\) last takes at most
\(d-1\) adjacent swaps. This is why there are no higher-dimensional
tables.

Over all directions there are \(O(d^2)\) swaps. Averaging the failures
over starting points and their marked labels, using the lower bound
on the mean number of choices, gives a \emph{single} starting pair
with total error \(O(d^2\mu)\) (Section~\ref{sec:transport}).
Following it in the fixed order gives a tuple at almost every point,
and moving \(i\) last gives a polynomial on every direction-\(i\)
line where the upward match succeeds. Using zero when a match fails,
the sum over directions of the point-versus-line disagreement rates
is \(O(d^2\mu)\), as is the fraction of undefined paths.

The averaging here counts a point with three marked labels three
times, and a point with none zero times. We fix one of these occurrences
before choosing any destination. If we were free to choose a new label
for each destination, even three points on the same line could be
reached by three unrelated polynomials. Changing the last coordinate
only after reaching that line is what gives all of them a common
line polynomial.

\paragraph{Recovering the Assignment.}
The axis-parallel low-degree test of Babai, Fortnow and Lund now
applies in its bounded-individual-degree form
\cite[Lems.~5.10--5.11, Rem.~5.15]{bfl}. To see the interpolation
step, consider two variables. A degree-two prescription on a vertical
line is determined by its values on three horizontal lines. If the
fits on those three lines give the prescribed values, interpolation is
correct on the entire vertical line. Lemma~\ref{th:fit} chooses slices
with sufficiently few disagreements and gives one tuple of polynomials
over \(\F_Q(T)\) of individual degree at most two and point error
\(O(d^2\mu+d/Q)=o(1)\). Classical line and plane tests also recover
a polynomial from local information \cite{rs,as-test,razsafra}. Here
the work was to get a single set of point values out of signed integers.

At a \(1-o(1)\) fraction of points the fitted tuple agrees with a
marked point label and hence satisfies all eleven identities there.
For each identity the difference of its sides has total degree at most
\(7d\) in \(\vv Y\). The clause test gives the largest bound. Its
known selector has degree at most \(d\), and each of its three
literal factors has degree at most \(2d\), even before we know which
index block it depends on. On the other side a quotient of degree
at most \(2d\) is multiplied by just \(g(Y_i)\).
A nonzero polynomial of degree at most \(7d\) vanishes
on at most a \(7d/Q\) fraction of \(\mathcal U^d\)
\cite{schwartz,zippel}. Thus the identities hold as polynomials.
For example, \(Y_1-(T-a)^r\) vanishes on the slice with
\(Y_1=(T-a)^r\), exactly a \(1/Q\) fraction of the points. Although
the coefficients are rational functions of \(T\), the root bound
counts roots in \(Y_1,\ldots,Y_d\). This is what lets us pass from
identities on evaluation points to statements about binary indices.
The fit also preserves the block on which each assignment component
depends. In a direction outside that block the prescribed component
is constant. Two distinct polynomials of degree at most two agree
at only two nodes, so the fitted component is constant on almost
all lines in that direction. The coefficients of its positive powers
vanish on almost all choices of the other coordinates, and the same
root bound makes them zero identically.

We can finally evaluate the fitted polynomials back on the Boolean
cube, where \(g(0)=g(1)=0\). The first identity gives a bit at each
variable index, the next two make all three copies give that same bit,
and the last eight exclude the assignment that falsifies each clause.
Thus any nonzero lattice vector of length at most \(2\tau\) gives
a satisfying assignment.

\subsection{The Gap and the Running Time}\label{sec:warm-gap}
With \(R=\lceil\sqrt\tau\rceil\), a satisfiable input gives a vector
of length at most \(R\), and on an unsatisfiable input every nonzero
vector is longer than \(2\tau\ge\sqrt\tau R\). Even on a plane,
each of the \(3+11d\) components has at most nine free monomials,
each with \(O(rd)=O(d^2)\) coefficients over \(\F_Q\). Consequently
\[
 n\le\tau Q^{O(d^3)},\qquad
 \log_2 n=O(d^4),\qquad
 \log_2\sqrt\tau\ge\tfrac12d\log_2 Q\ge\tfrac12d^2 .
\]
In particular \(\sqrt\tau\ge2^{(\log_2 n)^{1/3}}\) for all sufficiently
large \(d\). Trial division, enumeration of the tables and integer
matrix multiplication take \(2^{O((\log(s+2))^4)}\) bit operations.
Bounded input sizes can be decided directly, with the one-dimensional
basis \([1]\) for YES or \([2]\) for NO and radius one.

\subsection{Changes for the Polynomial-Time Reduction}\label{sec:changes}
Two quantities cost us quasipolynomial time. There are \(Q^d\)
point tables, and even one table has an entry for every possible
coefficient array. We reduce them in different ways.

\paragraph{Fewer Evaluation Points.}
Instead of giving each variable a binary index, we use \(b\) digits
in base \(b\), where \(b\) is the least integer with \(b^b\ge s+2\).
Now \(d=3b\), and interpolation has degree less than \(b\) in each
digit. With a prime \(b^{48}<p\le2b^{48}\), the \(p^{3b}\) comparison
points already suffice for the matching argument and are polynomially
many in \(s\), since \(b\log b=O(\log(s+2))\). Section~\ref{sec:polynomials}
also proves recovery when incident tables disagree on a few labels.

\paragraph{Shorter Answers to the Same Tests.}
Suppose we tried to store a five-bit string by keeping its first three
and last three bits separately. One choice on each side, agreeing on
the middle bit, determines the string. But the two sets
\[
        \{\mathtt{00000},\mathtt{10001}\},\qquad
        \{\mathtt{00001},\mathtt{10000}\}
\]
give exactly the same two sets of triples. A short vector can mark
several entries, so we must be able to recover their pairing too.

We first write the polynomial tests as Boolean circuits and append
every wire value to the bits encoding the coefficients. Checking an
AND gate now reads just its two inputs and output. To compare a plane
with a line, the plane circuit computes the line coefficients and we
compare its output bits with the line's input bits. We view the \(D\)
bits of the extended answer as a vector \(\vv x\) over a second field
\(\F_q\). A linear measurement with coefficients \(h_i\) returns
\(\sum_i h_ix_i\). The measurement \(X^j\), where \(h_i\) are written
as coefficients of a polynomial in \(X\), simply returns the wire \(x_j\).

The two fields play different roles here. For example, computing a
coefficient on a line may require a multiplication modulo \(p\).
The Boolean circuit carries out that multiplication and writes the
result in bits. Over \(\F_q\) we only need to ask for those bits. Thus
two tables can compare the result bit by bit using linear measurements
even though the computation that produced it used multiplication.

For each \(a\in\F_q\) one short table stores the answers to measurements
divisible by \((X-a)^t\). These form a space of dimension \(D-t\).
For a gate we adjoin its three wire measurements, so every such table can
check the gate and needs at most \(q^{D-t+3}\) entries. A projection
with many output bits can be split into simpler updates. For example,
adding \(x_0\) to \(x_1\) changes the answer to \(h\) by \(h_1x_0\).
For that update it suffices to retain the one extra measurement \(x_0\).

For a small example of the subspaces themselves, suppose \(D=4\),
\(t=1\), and there are no extra wires. At \(a=0\), a basis of the
retained measurements is \(X,X^2,X^3\), so the answers are
\(x_1,x_2,x_3\). At \(a=1\), we can use \(X-1,X(X-1),X^2(X-1)\).
The two short answers are therefore
\[
       (x_1,x_2,x_3),\qquad (x_1-x_0,\;x_2-x_1,\;x_3-x_2).
\]
The last two differences can also be computed from the first tuple.
These are exactly the shared measurements, since a polynomial on
the intersection is a multiple of \(X(X-1)\) of degree less than
four. Once they agree, the first difference from the second tuple
determines the missing \(x_0\). The actual reduction takes \(t>3\)
so that a table still gets shorter after we adjoin the wires of a gate.

Two tables compare their answers on their common measurements. If an
answer there occurs once on each side, we get a pair. The two spaces
span the full measurement space, so that pair determines one long
label. A third table checks the pairing. We follow each member of the
pair to this table. Both candidates there agree on the triple
intersection, so if its restriction is unique they are the same
candidate. Its two overlaps span the third space, which determines all
its values. Section~\ref{sec:subspaces} uses the derivative estimate
again to bound the number of ambiguous matches. This gives one set of
long labels that accounts for almost all marked entries in each short
table, including the table with the most marks.

Why is agreement at each table important? All the odd weights of a
nonzero vector could lie in one table. Good agreement on average over
the tables might allow us to miss that one entirely. For any specified
table, we compare it with a random second table on their overlap.
Most labels on which the first table disagrees with the reconstructed
set remain distinct there. The second table is accurate on average,
and the two original tables agree on the overlap up to their comparison
error. Together these bound the number of labels missed even at the
specified table.

\paragraph{Minding the Gap.}
The alphabet reduction in Section~\ref{sec:alphabet} can be repeated:
its output also consists of linear comparisons and tests of at most
three measurements. Until the last round, we need only describe these
maps. At the last round there are \(\tau\) tables of \(n/\tau\) entries
and we actually write them down. A satisfying vector still costs just
\(\sqrt\tau\). If a nonzero vector had length at most
\(\lceil\sqrt\tau\rceil n^{1/2-\varepsilon}\), the maximum number \(M\)
of odd entries in any one table would satisfy
\[
          M\le 4\tau n^{1-2\varepsilon},\qquad
          \frac{M}{n/\tau}\le\frac{4\tau^2}{n^{2\varepsilon}} .
\]
The square in the Euclidean norm is where the exponent \(1/2\) comes
from. Section~\ref{sec:parameters} keeps \(\tau\) small enough that
\(n^{2\varepsilon}\) absorbs this cost. At the same time even a triple
intersection retains enough measurements to distinguish nearly all
members of sets of size \(2M\). In a round with \(D\) measurements,
imposing divisibility by three distinct factors \((X-a)^t\) leaves
at least \(D-3t\) independent measurements. We stop while their
\(q^{D-3t}\) possible answers still outnumber the candidates with
room to spare. Each round shortens a label by a constant fraction
for fixed \(\varepsilon\), so only \(O_\varepsilon(\log b)\) rounds
are needed. Reversing the rounds then leaves
\((1-o(1))M>0\) labels in some original table and sufficiently few
errors on every comparison to read an assignment as before.

We can also see at this point why the output has polynomial size.
If \(D_f\) is the number of measurements at the last round, the
number of entries we write is precisely \(\tau q^{D_f}\).
Section~\ref{sec:sizes} bounds \(\tau\) by \(p^{2d}\) and
\(D_f\log q\) by \(O_\varepsilon(d\log p)\). Since
\(d\log p=O(\log(s+2))\), both the number of tables and the number
of entries per table are polynomial in the formula length \(s\).

\paragraph{Other $\ell_p$ Norms.}
In the \(\ell_p\) norm with \(1\le p<2\), an integer vector supported
on \(w\) entries has length at least \(w^{1/p}\), while the satisfying vector has length
\(\tau^{1/p}\). In particular, in \(\ell_1\) every occupied entry
costs at least one, so the support bound gives nearly a factor of \(n\).

For \(p>2\) we use the Euclidean gap we have already proved. Suppose,
for instance, that a table had just two entries. The map
\((u,v)\mapsto(u+v,u-v)\) takes either choice \((1,0)\) or \((0,1)\)
to a pair of signs, and multiplies \emph{every} Euclidean length by
\(\sqrt2\). A Hadamard matrix does the same for a table padded to a
power-of-two width \(h\), with length multiplier \(\sqrt h\).
After applying it to each of the \(\tau\) tables, the satisfying
vector has absolute value one in all \(N=\tau h\) coordinates.
Writing \(\mat U\) for this map on the padded lattice, we get
\[
   \frac{\|\mat U\vv z\|_p}{N^{1/p}}
       \ \ge\ \frac{\|\mat U\vv z\|_2}{\sqrt N}
       \ =\ \frac{\|\vv z\|_2}{\sqrt\tau}.
\]
At \(p=\infty\) the satisfying length is one. On a NO instance some
coordinate therefore has magnitude at least \(\|\vv z\|_2/\sqrt\tau\).
The padding in Section~\ref{sec:allnorms} increases the dimension by
less than a factor of two.

\section{Encoding and Recovering a Satisfying Assignment}\label{sec:polynomials}
Let the input be a \(3\)-CNF formula of bit length \(s\). We now
prove that the polynomial consistency constraints still determine a satisfying assignment. Compared with
Section~\ref{sec:warmup}, we change the radix used to name a variable
and allow the sets recovered from shorter tables to disagree slightly.
The first change keeps the number of points polynomial in \(s\).
For the second we will count the labels lost at each match.
Sections~\ref{sec:digits} and~\ref{sec:nodes} define the polynomials
and their evaluation points. Section~\ref{sec:jets} bounds collisions
when one coordinate is fixed. This lets us match answers along paths
in Section~\ref{sec:transport} and recover a single assignment in
Section~\ref{sec:fit}.

\subsection{Indexing the Variables and Clauses}\label{sec:digits}
We use the least integer \(b\ge2\) with \(b^b\ge s+2\) and work in
the prime field \(\F_p\), with \(p>b\) chosen in
Section~\ref{sec:parameters}. The digits \(\mathcal D=\{0,\ldots,b-1\}\)
therefore represent distinct field elements. We number the variables
starting at zero. The index \(\vv u=(u_1,\ldots,u_b)^{\mathsf T}\)
of a variable is its number in base \(b\), padded with leading zeros.
For example, in base three, variable number five has index
\((0,1,2)^{\mathsf T}\).
There are \(b^b\) indices and at most \(s\) variables, so the index
identifies the variable uniquely. An assignment, extended arbitrarily
to the unused indices, is now a function \(a:\mathcal D^b\to\{0,1\}\).

The reason for using several digits is that we can interpolate one
digit at a time. For each \(v\in\mathcal D\) define
\[
 l_v(W)=\prod_{u\in\mathcal D\setminus\{v\}}\frac{W-u}{v-u}.
\]
Its values on \(\mathcal D\) are one at \(v\) and zero elsewhere.
For \(\vv{u}\in\mathcal D^b\) put \(I_{\vv{u}}(\vv{Z})=\prod_{i=1}^b l_{u_i}(Z_i)\).
The polynomial \(A(\vv{Z})=\sum_{\vv{u}\in\mathcal D^b}a(\vv{u})I_{\vv{u}}(\vv{Z})\) takes the
assigned bit at each index. Its \emph{individual degree}, the largest
degree in any one variable, is less than \(b\), even though it specifies
\(b^b\) bits. In particular, interpolating a proposed assignment
is part of completeness. The reduction can construct the selectors from the formula
without knowing any assigned bits. A univariate assignment polynomial plays
a related role in the evaluation tables of OpenAI \cite[Chap.~7]{openai};
using variable indices bounds the degree in each coordinate here.

\paragraph{Enforcing a Clause.}
A clause has at most three literal positions. We therefore use three independently
varying indices. Together the three index blocks
\(\vv{Y}^{(1)},\vv{Y}^{(2)},\vv{Y}^{(3)}\) give a tuple \(\vv Y\)
with \(d=3b\) coordinates \(Y_1,\ldots,Y_d\). Its possible values
at variable indices form the \emph{interpolation domain} \(\mathcal D^d\). We want three polynomials \(A_j\), each depending only on block
\(j\); for a satisfying assignment each is a copy of \(A\) on that block.
This block dependence is required of the local data below and must be
proved for the polynomials ultimately recovered. The equations must also check that the copies agree as
functions on indices, and also that the clauses are satisfied.

The following polynomials, unlike the \(A_j\), are known from the
formula. For \(j=2,3\), define
\[
  E_{1j}(\vv{Y})=\prod_{i=1}^b\sum_{v\in\mathcal D}
                  l_v(Y_i^{(1)})l_v(Y_i^{(j)}).
\]
On the interpolation domain this is one if indices \(1\) and \(j\) are equal,
and zero otherwise. If the formula contains an empty clause, the reduction
returns the fixed NO instance specified in Section~\ref{sec:soundness}.
We may therefore assume that each clause is nonempty. Repeating a
literal in a shorter clause gives it three positions.
For an ordered sign pattern \(\sigma\in\{+,-\}^3\), let \(C_\sigma\)
be the \emph{set} of triples of indices occurring with those signs, and set
\[
 S_\sigma(\vv{Y})=\sum_{(\vv{u}_1,\vv{u}_2,\vv{u}_3)\in C_\sigma}
                         \prod_{j=1}^3 I_{\vv{u}_j}(\vv{Y}^{(j)}).
\]
At a triple of indices this polynomial is precisely its membership
indicator in \(C_\sigma\). A repeated clause is counted only once.

For a Boolean value \(x\), put \(b_+(x)=1-x,\ b_-(x)=x\); these are the
indicators that a positive or negative literal, respectively, is
false. We require the following eleven expressions to vanish at
every point of the interpolation domain:
\begin{equation}\label{eq:sattests}
 A_1(A_1-1),\qquad E_{1j}(A_1-A_j)\quad(j=2,3),\qquad
 S_\sigma\prod_{j=1}^3 b_{\sigma_j}(A_j)\quad(\sigma\in\{+,-\}^3).
\end{equation}
The first condition makes \(A_1\) Boolean. If an index \(\vv u\) occurs in
both the first and second positions, \(E_{12}=1\) there, so the two
copies must give the same bit for that variable. The same holds for the third
copy. Consider, for instance, a clause \(x_{\vv u}\lor\neg x_{\vv v}\lor x_{\vv w}\).
At its triple of indices the selector for \((+,-,+)\) is one, so
the corresponding equation reads
\[
                  (1-A_1(\vv u))\,A_2(\vv v)\,(1-A_3(\vv w))=0 .
\]
It rules out exactly the triple \((0,1,0)\) that falsify this clause.
Thus the conditions hold exactly when the values describe a single
Boolean assignment satisfying all clauses. No condition requires the
polynomials to take Boolean values away from variable indices.

\subsection{Where the Comparisons Are Made}\label{sec:nodes}
We have used the \(b\)-digit strings to name the Boolean variables.
Each padded clause specifies three variable indices.
We also need a larger evaluation domain. Its points, lines, and planes
are where we compare proposed values and restrictions of the assignment
and quotient polynomials.

The evaluation points belong to \(K_0=\F_p(T)\), the field of
rational functions in the indeterminate \(T\). For an integer
\(1\le r<p\), we use the set \(\mathcal U=\{z_a:a\in\F_p\}\), where
\(z_a=(T-a)^r\). The coefficient of \(T^{r-1}\) in
\(z_a\) is \(-ra\), so these are \(p\) distinct nodes. We place the comparison tables on the product \(\mathcal U^d\).
A point of \(\mathcal D^d\), by contrast, specifies three variable indices. Some indices are unused, and a triple
need not occur in a clause. We can
afford many more evaluation points per coordinate than digits: taking \(p\) polynomial in \(b\) still gives only
\(p^{3b}=(s+2)^{O(1)}\) points, since the minimality of \(b\) gives
\(b\log b=O(\log(s+2))\).
Substitution at a node leaves \(T\) free. For example,
\(f_0(T)+Yf_1(T)\) evaluates to \(f_0(T)+(T-a)^rf_1(T)\);
reducing this value modulo \((T-a)^r\) recovers the first \(r\)
coefficients of \(f_0\) about \(a\).

\paragraph{Making Tests on One Domain Imply Constraints on the Other.}
We need an identity that can be checked on \(\mathcal U^d\) and that
forces \eqref{eq:sattests} on \(\mathcal D^d\). Let
\(g(W)=\prod_{v\in\mathcal D}(W-v)\). For each of the eleven
expressions \(F\) in \eqref{eq:sattests}, the proposed answer also
supplies \(d\) polynomials \(U_{F,i}\). We require the identity
\begin{equation}\label{eq:division}
                       F(\vv{Y})=\sum_{i=1}^d g(Y_i)U_{F,i}(\vv{Y}).
\end{equation}
If this is an identity, its right-hand side vanishes on the interpolation domain \(\mathcal D^d\). This implication remains true over any extension field of
\(\F_p\); it will apply even when the polynomials we recover have
coefficients in \(K_0\). The converse is the vanishing criterion for a Cartesian product in Alon's Combinatorial Nullstellensatz
\cite[Thm.~1.1]{alon}. We give the division argument to keep track
of the individual degrees of the quotients.

Conversely, a satisfying assignment supplies all the required
polynomials over \(\F_p\). Its interpolated polynomial \(A\) gives the three copies. Each expression \(F\) has individual degree at most \(2(b-1)\):
the three literal factors involve disjoint blocks, and each known
indicator has degree at most \(b-1\) in any one variable. We divide \(F\)
by the monic \(g(Y_1)\), then divide each successive remainder by
\(g(Y_2),\ldots,g(Y_d)\) in turn. Subtracting a multiple of any \(g(Y_i)\)
does not change values on the interpolation domain. Division by the monic
\(g(Y_i)\in\F_p[Y_i]\) does not increase degrees in the other variables,
in either the quotient or the remainder. The final remainder has degree
less than \(b\) in every variable and vanishes on \(\mathcal D^d\);
by univariate interpolation in each variable in turn it is zero.
The \(d\) quotients give \eqref{eq:division}. In particular all
assignment and quotient polynomials have individual degree at most
\(B_*=2b\), the common degree bound used below.

\paragraph{Tables for Points, Lines, and Planes.}
A \emph{coordinate slice} of \(\mathcal U^d\) is obtained by
fixing some coordinates at nodes of \(\mathcal U\) and allowing the others
to range independently over \(\mathcal U\). We use slices with \(j=0,1,2\)
free coordinates: points, coordinate lines, and coordinate planes.
Each slice gets one table. A \emph{polynomial label} there is a
tuple of \(3+11d\) polynomials, one for each \(A_j\) and \(U_{F,i}\).
Each is a polynomial over \(\F_p\) in \(T\) and the free variables,
of degree at most \(B_*\) in each free variable and at most
\(B_*r(d-j)\) in \(T\). These bounds include restrictions of the
polynomials just constructed: fixing one variable at \((T-a)^r\)
adds at most \(rB_*\) to the \(T\)-degree. As a polynomial in its
free variables, a label can also be read as a tuple over \(K_0\).

A polynomial label is \emph{admissible} if each assignment component is
constant in every free direction outside its own block and, at a
point, all eleven identities \eqref{eq:division} hold in \(\F_p[T]\).
The point evaluates the known \(g,E_{1j},S_\sigma\) at its specified
coordinates. For a plane and one of its coordinate lines, or a line
and one of its points, call the ordered pair an \emph{incidence}.
The larger slice gives the tuple obtained by substituting the
additional fixed coordinate; the smaller supplies its full tuple.
For instance, a line label gives its value at a point, whereas a
plane label restricts to a polynomial on the entire line. The assignment
and quotients above give one admissible label per slice and equal images
on every incidence. This proves completeness of the polynomial constraints.

\paragraph{Comparing Sets of Labels.}\label{sec:parities}
We will use the following notation to compare candidate sets with small errors.
For a map \(f\) from labels to their possible images and a set \(S\)
of marked labels, let
\[
       f_*S=\{y:\#\{\sigma\in S:f(\sigma)=y\}\text{ is odd}\}.
\]
For example, if three marked labels project to \(y,y,z\), with
\(y\ne z\), then \(f_*S=\{z\}\). We call \(f_*S\) the
\emph{pushforward modulo two}. Each surviving image has at least
one preimage, so \(|f_*S|\le |S|\).
Write \(\Delta(S,S')=|S\mathbin{\triangle}S'|\) for the distance
between two sets. Adding fiber sizes modulo two shows that these
pushforwards compose, that \(f_*(S\triangle S')=f_*S\triangle f_*S'\),
and hence that applying a projection map cannot increase distance.
We sometimes call the set of marked labels at a table its \emph{list}
of candidates. Its \emph{list size} is the cardinality of this set.
A marked label is a \emph{colliding label} under a given map if a
different marked label in the same table gives the same image.
We count the collision fraction as zero when the list is empty.

\subsection{Bounding Collisions under a Restriction}\label{sec:jets}
In the warm-up, the odd weights gave a set of candidate polynomial
tuples in each table. Here we allow any small set of candidates and
bound how many become indistinguishable when we fix one coordinate
at a uniform node. The substitution in
Section~\ref{sec:nodes} reduces the question to telling univariate
polynomials apart by their remainders. We prove the requisite estimate
here, immediately before applying it to polynomial restrictions.

Over a prime field \(\F_Q\), for an integer \(1\le h<Q\) define the
\emph{\(h\)-jet} of a polynomial \(f\) at \(a\) to be the vector
\(\jet_h f(a)=(f(a),f'(a),\ldots,f^{(h-1)}(a))^{\mathsf T}\) of its formal
derivatives. For \(h=2\) the value alone cannot distinguish \(f(Z)=Z\) from
the constant polynomial \(g(Z)=a\) at \(a\), but their first
derivatives there are \(1\) and \(0\). In general these \(h\)
entries specify the remainder modulo \((Z-a)^h\), since the
coefficient of \((Z-a)^i\) is \(f^{(i)}(a)/i!\) for \(i<h\).
Multiplicity codes store precisely this kind of information, namely
a polynomial value and its low-order derivatives at the same point
\cite{ksy-multiplicity}.

For any map on \(j\) distinct inputs, call \(j\) minus its number of
distinct outputs the \emph{image deficit}. The inputs with a given
image form its \emph{fiber}. The number of colliding labels is
at most twice this deficit: a fiber of size \(v\ge2\) contributes \(v\)
colliding labels and \(v-1\) to the deficit. We will need both counts.

Dinur bounded the probability that \emph{any} two candidate
polynomials agree at a point by summing over pairs
\cite[Prop.~2]{dinur-infty}. Our sets can be larger than the field.
We can afford collisions at every node, provided that, on average,
only a small fraction of the labels collide.
Guruswami, Umans and Vadhan used polynomial codes to give small sets
of inputs many distinct neighbors in an unbalanced expander
\cite{guv}. Kalev and Ta-Shma obtained such expansion from derivative
evaluations, using a differential-equation argument from Kopparty's
work on list-decoding multiplicity codes \cite{kopparty-list,kt}.

We adapt Kalev and Ta-Shma's proof of their Theorem~3 by bounding the
degree of their auxiliary polynomial in each variable separately.
We will apply the estimate twice, first to
polynomial labels and then to linear functionals on subspaces.
\begin{lemma}[Collisions of Derivative Evaluations]\label{th:jet}
Let \(j\ge1\) distinct polynomials over the prime field \(\F_Q\) have
degrees \(<D\le Q\). For \(1\le h<Q\) put
\(l=\lfloor(Qj)^{1/(h+1)}\rfloor\) and suppose \(D_R=(1+hD)l<Q\).
For uniform \(a\in\F_Q\), the map \(f\mapsto\jet_h f(a)\) has
expected image deficit at most \(jD_R/Q\) and expected number of
colliding labels at most \(2jD_R/Q\).
\end{lemma}
\begin{proof}
\emph{An identity for the whole set.}
In the \(h+1\) variables
\(Z,Y_0,\ldots,Y_{h-1}\) there are \((l+1)^{h+1}>Qj\) monomials with
each exponent at most \(l\). There is thus a nonzero linear combination
\(R\) of these monomials that vanishes at every \((a,\jet_h f(a))\):
these points impose at most \(Qj\) homogeneous linear equations on
its coefficients. After substituting \(f,f',\ldots,f^{(h-1)}\) for the
\(Y_i\), the degree in \(Z\) is at most \(D_R<Q\). The resulting
univariate polynomial vanishes at all \(Q\) field elements, so it
vanishes identically for each of our \(j\) polynomials \(f\).

\emph{A polynomial with many unique images.}
Among these polynomials \(R\), one of least total degree depends on some \(Y_i\),
since a nonzero polynomial in \(Z\) alone of degree \(<Q\) cannot
vanish everywhere. For the largest such \(i\), the partial derivative
\(R_{Y_i}\) is nonzero because \(l<Q\), and it has smaller total degree.
If it vanished after substitution for every \(f\), it would itself
be an admissible choice of smaller total degree. Thus some \(f\)
makes the substitution in \(R_{Y_i}\) nonzero. Its value is nonzero at all but at most
\(D_R\) field elements. At any such \(a\), no other polynomial \(g\)
in the set can have the same jet. Indeed, let \(\nu\) be the order
of vanishing of \(f-g\) at \(a\), that is, the largest exponent for
which \((Z-a)^\nu\) divides \(f-g\). Equal jets would give
\(h\le\nu<D\le Q\).
In the difference between the two substituted identities for \(R\),
expand about the derivatives of \(f\). The linear term involving
\(R_{Y_i}\) has order exactly \(\nu-i\): the leading coefficient of
the \(i\)-th derivative of \(f-g\) is nonzero because
\(\nu(\nu-1)\cdots(\nu-i+1)\ne0\) in \(\F_Q\).
A lower-order derivative has greater order of vanishing, and a product
of two differences also has greater order since \(\nu-i\ge1\).
The term of order \(\nu-i\) cannot cancel, a contradiction.

\emph{Counting the distinct images.}
We have identified at least \(Q-D_R\) distinct pairs
\((a,\jet_h f(a))\) not attained by any other polynomial in the set.
After removing \(f\), the same argument applies to the remaining
polynomials with the same degree bound. None of their pairs was among
the pairs just counted for \(f\). Thus there are at least \(j(Q-D_R)\) distinct pairs
among \(Qj\) input pairs. Dividing their deficit by \(Q\) bounds the
mean image deficit; doubling it bounds the mean number of colliding labels.
\end{proof}

\paragraph{Application to a Pair of Incident Slices.}
For a polynomial tuple \(\vv P\) on a line or a plane, select the free
variable \(Y\) to be fixed. Write
\(\vv P=\sum_{i=0}^{B_*} \vv{f}_i(T)Y^i\), where \(\vv{f}_i(T)\) is a vector
listing the coefficients in all components and, for a plane, in all
powers of the other free variable. To apply the univariate estimate,
one can \emph{pack} a column \(\vv g=(g_0,\ldots,g_{m-1})^{\mathsf T}\) of univariate
polynomials of degrees \(<w\) into the single polynomial
\(g_{\rm pack}(T)=\sum_{j=0}^{m-1} T^{jw}g_j(T)\). The disjoint
coefficient intervals make this injective. If two vectors agree
entrywise modulo \((T-u)^r\), their packed polynomials agree modulo
that power as well. Only this direction is needed.
\begin{lemma}[Collisions under a Coordinate Restriction]\label{th:fold}
Consider at most \(p^\kappa\) distinct polynomial labels on a line or a
plane, for \(\kappa\ge0\), with the coefficient vectors just described
packed into polynomials of degree \(<P_0\le p\).
Suppose \(r>4(\kappa+2)\) and \((1+rP_0)p^{1/4}<p\).
Upon setting \(Y=(T-u)^r\) for uniform \(u\in\F_p\), the expected
fraction of colliding labels is at most \(2(B_*+1)(1+rP_0)p^{-3/4}\).
\end{lemma}
\begin{proof}
For a set of \(j\le p^\kappa\) distinct coefficient vectors, apply
Lemma~\ref{th:jet} with \(Q=p,\ D=P_0,\ h=r\) to their packed
polynomials (the empty set has zero deficit). Since
\((\kappa+1)/(r+1)<1/4\), we have \(D_R\le(1+rP_0)p^{1/4}<p\).
The expected deficit in their number of distinct jets is therefore
at most \(\xi j\), where \(\xi=(1+rP_0)p^{-3/4}\).

This controls distinct coefficient values, not yet distinct labels.
Two labels can share several initial coefficients, and one next
coefficient may occur in many more labels than another. We bound
the loss one common prefix at a time, weighting each next coefficient
by the number of labels having it.
The first coefficient partitions the labels into classes. The second partitions each class further, and so on.
Inside a class with common prefix \(\vv{f}_0,\ldots,\vv{f}_{i-1}\), equal evaluations
force the next coefficient vectors to agree modulo \((T-u)^r\): subtract the common
prefix, divide by \((T-u)^{ri}\), and reduce modulo \((T-u)^r\). In particular their packed jets agree.
A prefix class \(C\) has a child \(C_{\vv g}\) of size \(w_{\vv g}\) for each next
coefficient \(\vv{g}\). At fixed \(u\), let \(L(C)\) be the size of \(C\)
minus its number of distinct evaluations. Here \(J\) ranges over groups of children whose packed coefficients
have the same jet. Different buckets
have disjoint evaluations; within a bucket their union retains at
least the evaluations of a largest child. Hence
\[
 L(C)\le\sum_{\vv{g}} L(C_{\vv{g}})+
       \sum_J\left(\sum_{\vv{g}\in J} w_{\vv{g}}-\max_{\vv{g}\in J}w_{\vv{g}}\right).
\]
The second term is the charge at this prefix. Counting each integer
weight one level at a time gives its equivalent expression
\[
 \sum_{v\ge1}\left(|\{\vv{g}:w_{\vv{g}}\ge v\}|-
           |\{\jet_r g_{\rm pack}(u):w_{\vv{g}}\ge v\}|\right)
\]
where \(g_{\rm pack}\) denotes the packed polynomial for \(\vv{g}\).
For example, three children of sizes \(4,2,1\) in a single bucket
contribute \(4+2+1-4=3\): levels \(v=1,2\) contribute \(2,1\),
respectively, and the higher levels contribute zero. This is an
upper bound on the additional deficit, not a count of colliding pairs.
The mean charge is at most \(\xi\sum_{\vv g} w_{\vv g}\) by the distinct-jet
bound applied at each weight level. Iterate the prefix inequality:
the leaf classes are singletons and the classes at each of the
\(B_*+1\) positions partition the original labels. Thus the mean
deficit is at most \((B_*+1)\xi\) times their number. Double it to
count colliding labels.
\end{proof}

\subsection{Matching Labels Along Coordinate Lines}\label{sec:transport}
We now pass from comparisons of \emph{sets} of labels to one
tuple at each point reached from a given starting label. A line allows us to
match a choice at one point to a choice at another. A plane serves a
different purpose: it lets us check whether changing two coordinates
in opposite orders leads to the same choice.

Suppose we are given a set \(S_F\) of admissible labels at every slice
\(F\), and let \(k=\max_F |S_F|>0\). At every incidence
\(F\supset G\), let the distance between the pushforward modulo two of \(S_F\)
under restriction and \(S_G\) be at most \(e\). Assume also that, for
each fixed line or plane \(F\) and every one of its free directions,
fixing the corresponding coordinate at a uniform node produces at
most \(\mu_{\rm eval}k\) colliding labels in expectation in \(S_F\).
Lemma~\ref{th:fold} will give this last estimate once the allowable
set size is chosen. Put \(a_0=\mu_{\rm eval}k+e\).

For such an incidence, call \(F\) the parent and \(G\) the child.
We match a parent label to its restriction in \(S_G\) only if it is
the unique parent label with that image. The result is a
\emph{partial bijection}: it pairs subsets of the two sets one-to-one
and leaves everyone else unmatched. If \(C\) parent labels collide,
at most \(C+e\) labels on either side are unmatched. On the parent
side discard the \(C\) colliding labels; each remaining unmatched image
is a discrepancy. On the child side, a label with no preimage costs
one discrepancy, and at most \(C\) images can have multiple preimages.
Along a sequence of matches, missed counts add as upper bounds: any
particular missed label has at most one preimage through the preceding
matches.

\paragraph{Finding Enough Choices at Points.}
Write \(\bar k=\mathbb E_{\vv{x}\in\mathcal U^d}|S_{\vv{x}}|\), the mean number of candidates at a point. We have \(\bar k\ge k-2a_0-d(\mu_{\rm eval}k+2e)\).
To see this, start on a slice with a list of size \(k\) and reach a point by fixing
at most two free coordinates, each at a uniform node. The mean loss
per step is at most \(a_0\); some point thus has list size at least
\(k-2a_0\). If a point has list size \(v\), any line through it has list size
at least \(v-e\), since the pushforward modulo two cannot increase size. A
uniform new point on that line has expected list size at least
\(v-\mu_{\rm eval}k-2e\). Starting at the point just found, resample
all \(d\) coordinates in turn. The final point is uniform, which proves
the claim.

\paragraph{Changing the Order of the Coordinates.}
Suppose the starting point \(\vv w\) and destination \(\vv x\) are
independent and uniform in \(\mathcal U^d\). We replace the coordinates
of \(\vv w\) by those of \(\vv x\) in the order \(1,\ldots,d\).
A move along a line follows the partial bijection
from the starting point \emph{up} to a line label and then \emph{down}
to the ending point. For a given starting label this procedure,
called its \emph{transport}, is undefined if any match is missing.
The expected number of labels in \(S_{\vv{w}}\) with undefined transport
is at most \(2da_0\): each step has two endpoints, each uniform
conditional on the line.

To interchange two adjacent steps, consider the rectangle in the
plane of their two varying coordinates. The other coordinates are
fixed; conditional on them, the two old and two new values are
independent and uniform (old and new values may coincide).
A plane label can be followed down to all four side lines and from
each side to both endpoints, except for an expected \(12a_0\) plane
labels: there are four plane-to-line and eight line-to-point
incidences. Each side is uniform in its direction within the plane;
each corner is uniform on a given incident side, conditional on that
side. Pulling failures back through a partial bijection cannot increase
their number. Every surviving plane label yields the same tuple at
the opposite corner on both routes, since both routes evaluate the
same plane polynomial. Conversely, starting at the first corner,
the reverse path up a side line to the plane misses at most \(2a_0\)
corner labels in expectation. Thus the expected number of starting
labels that fail to follow equal, defined routes across the swap is
at most \(14a_0\). A common initial part of the path pulls these exceptions
back injectively; a common final part treats equal labels identically.

Fix a point \(\vv{w}\) and one of its marked labels
\(\sigma\in S_{\vv{w}}\). We will use this same starting pair for
every destination. Let \(\vv f(\vv{x})\) be the tuple reached in
the order \(1,\ldots,d\), or
the zero tuple if undefined. To prescribe a polynomial on a line
in direction \(i\), move \(i\) last, follow the first \(d-1\)
directions, and use the line label matched at that point, or zero
if unavailable. The line is specified by \(\vv{x}_{-i}\), the coordinates of \(\vv{x}\) other than \(i\);
the prescription depends only on them and on the fixed starting occurrence. At most \(d-1\) adjacent swaps move \(i\) last.
If the original path is defined and no swap fails, its value is the
prescribed line value. We count each undefined original path at most
\(d+1\) times (once for being undefined and once per direction), and
each swap failure once. All of these counts are averaged over the same
uniform \(\vv{w},\vv{x}\), before we choose a starting occurrence. Their sum costs at most
\((d+1)2da_0+14d(d-1)a_0\) starting labels, with multiplicity.
Dividing by \(\bar k=\mathbb E_{\vv{w}} |S_{\vv{w}}|\) shows that for some occurrence
\begin{equation}\label{eq:transport}
 \Pr_{\vv{x}}[\text{undefined}]+
 \sum_{i=1}^d\Pr_{\vv{x}}[\vv f(\vv{x})\ne\text{prescribed \(i\)-line value at \(\vv{x}\)}]
 \ \le\ O(d^2 a_0/\bar k),
\end{equation}
whenever \(\bar k>0\). Indeed, the numerator of this average sums the exceptions over all
labels in \(S_{\vv{w}}\) before averaging over \(\vv{w}\); dividing by \(\bar k\)
therefore weights every pair of a point and a label equally.
All probabilities in this proof concern the analysis, not the reduction.

\subsection{Fitting a Polynomial and Reading the Assignment}\label{sec:fit}
The procedure has supplied point values and a polynomial on each
coordinate line. These polynomials need not agree everywhere, or even
come from one polynomial. Low-degree tests ask when local agreement
implies a global polynomial. Rubinfeld and Sudan gave a robust
characterization using restrictions to lines \cite{rs}, Arora and
Sudan analyzed random affine lines even at low agreement
\cite{as-test}, and Raz and Safra compared polynomial answers on
affine planes \cite{razsafra}. The role of our planes was to make
two routes across a rectangle agree. At this point we have a single
function on a Cartesian product and test only lines parallel to the axes,
with a degree bound in each variable. This is the setting of a tensor
product of univariate evaluation codes. Related tests include the
row and column comparisons of Polishchuk and Spielman \cite{ps},
tests of restrictions to coordinate hyperplanes for products of codes
by Ben-Sasson and Sudan \cite{bs-products} and by Chiesa, Manohar
and Shinkar \cite{cms}, and the quantum tensor-code test of Ji et al.~
\cite{tensor}.
The proof below follows the axis-parallel multilinearity argument of
Babai, Fortnow and Lund, who also describe the extension to bounded
individual degree \cite[Lems.~5.10--5.11, Rem.~5.15]{bfl}. We interpolate
across \(B+1\) parallel slices to obtain a candidate polynomial and
use the line disagreements to bound its error. The slices are used
only in the proof. The point function and its line prescriptions
come from following a single starting label through the point,
line and plane tables of the hypothesized short vector.

\begin{lemma}[Fitting Line Polynomials]\label{th:fit}
Let \(\mathcal V\) be a set of \(Q\) distinct elements of a field \(K\)
and let \(h,m\) be positive integers. On \(\mathcal V^h\) let the point data take
values in \(K^m\); prescribe on each coordinate line a vector of
univariate polynomials of degree at most a nonnegative integer \(B\).
For each \(i\), let \(E_i\) be the probability that at a uniform
point the data differ from the value prescribed on its direction-\(i\)
line. Write \(E=\sum_i E_i\), and put \(u=B+1\).
If \(E\le1/(64hu)\) and \(Q\ge128hu^2\), there is a vector of
polynomials of individual degree at most \(B\) whose \emph{point error}
(the fraction of points where it differs from the data) is at
most \(4E+2hB/Q\).
\end{lemma}
\begin{proof}
For any candidate of the claimed degrees with point error \(z\),
\[
                         z(1-z)\le 2E+hB/Q .
\]
We compare a uniform point with an independent uniform point by resampling one coordinate at a time.
The candidate is wrong at the start and correct at the end with
probability \(z(1-z)\), where correctness means agreement with the
point data. At a step from wrong to correct, one endpoint disagrees with the prescription, or the
prescribed and candidate line polynomials differ but coincide at the
new endpoint. The former costs at most twice the directional error.
For the latter, conditional on the line the new endpoint is uniform
and two different vector polynomials agree at at most \(B\) nodes.

\emph{Finding a fit on more than half the points.}
The inequality also holds for a candidate that is wrong almost
everywhere. We therefore first find one that agrees with the data on
more than half the points. To see where such a candidate comes from,
take \(B=1\) and two coordinates. Fit a polynomial on each of two
horizontal lines. On any vertical line where both fits give the
prescribed values, those two values determine the entire linear
polynomial. In general we use \(B+1\) parallel slices and fit on
each by induction. Once \(z<1/2\), dividing the inequality by
\(1-z\) gives the claimed error bound. Put \(\eta=1/(64hu)\) and
\(\beta=1/(8u)\). The parameters \(h,\eta,\beta\) stay fixed as we induct on the dimension of a slice. In any \(j\le h\)
dimensions, total error at most \(\eta\) implies a candidate of error
at most \(\beta\). For \(j=1\) use the prescribed line. For \(j>1\)
choose a direction with largest error and form slices by fixing that
coordinate to one node. Lines in that direction cross all the slices.
The mean total error within a slice, summed over the other directions,
is at most \((1-1/j)\eta\). At least a
\(1/j\) fraction of slices therefore satisfy the induction hypothesis.

For each slice, its \emph{crossing error} is the probability, at a
uniform point of that slice, that the data there disagree with the
prescription on the crossing line. Averaged over slices this is just
the directional error, at most \(\eta\), so at most a \(1/(2j)\)
fraction have crossing error greater than \(2j\eta\).
This leaves at least \(Q/(2j)\ge u\) qualifying slices with crossing
error at most \(2j\eta\). Interpolating the fitted polynomials of any
\(u\) of these slices gives a candidate in the crossing direction. On all but a fraction
\(u(\beta+2j\eta)\le5/32\) of crossing lines, all \(u\) values used
agree with the prescribed polynomial, so the entire line agrees.
The candidate's point error is thus at most \(5/32+\eta<1/2\).
The preceding inequality, in dimension \(j\), improves it to
\(4\eta+2jB/Q\le\beta\). This proves the induction; at the top use
the actual \(E\) in the same inequality.
\end{proof}

\begin{lemma}[Recovering an Assignment from Local Polynomials]\label{th:polydecode}
Fix a constant \(c>0\). Consider the polynomial tables of a formula with no empty clauses.
Suppose the sets of admissible labels satisfy the hypotheses of
Section~\ref{sec:transport}, with \(k>0\) and
\(\mu_{\rm eval}+e/k\le c b^{-20}\). If \(p\ge128d(B_*+1)^2\),
then for all sufficiently large \(b\) the formula is satisfiable.
\end{lemma}
\begin{proof}
Since \(d=3b\), the bound on \(\bar k\) gives \(\bar k=(1-o(1))k\),
and the right side of \eqref{eq:transport} is \(O(b^{-18})\).
The sum \(E\) of the directional errors satisfies this bound.
Apply Lemma~\ref{th:fit} over \(K_0\) with \(\mathcal V=\mathcal U\),
\(Q=p,\ h=d,\ B=B_*=2b\). Its lower bound on the number of evaluation points per coordinate is the displayed
lower bound on \(p\), and \(E\le1/(64d(B_*+1))\) for large \(b\).
In particular \(2dB_*/p=O(1/b)\). The fitting error plus the undefined-transport probability
is \(o(1)\). Off these exceptions the fitted tuple equals an admissible point
label. We must transfer two properties of those labels to the
polynomial tuple itself.

First, substitute the tuple in \eqref{eq:division}. Each of the
eleven differences between the two sides is a polynomial over \(K_0\)
in the \(d\) variables, of total degree \(O(bd)\); even before
block dependence is proved, there are only three literal factors.
A nonzero polynomial of total degree \(v\) vanishes on at most a
\(v/p\) fraction of this evaluation domain \cite{schwartz,zippel}. Indeed, if its degree in the last
variable is \(j\), its leading coefficient has total degree at most
\(v-j\). By induction that coefficient vanishes on at most a
\((v-j)/p\) fraction of the choices of the other coordinates. At each
remaining choice at most \(j\) last coordinates are roots. This proves
the assertion, starting with the univariate root bound. Since
\(O(bd)/p=o(1)\), agreement on \(1-o(1)\) of the evaluation points makes each
difference identically zero.

Second, fix a direction \(i\). The fitted and prescribed line
polynomials have mean disagreement \(o(1)\) at a uniform point,
by adding the fit error to direction \(i\)'s error in
\eqref{eq:transport}. Two nonidentical line tuples disagree on at
least a fraction \(1-B_*/p\) of their line, so on a majority of
the parallel lines the tuples are identical. If \(i\) is outside
block \(j\), the prescribed \(A_j\) is constant in that direction
(including when the default is zero). Each coefficient of a positive
power of \(Y_i\) in the fitted \(A_j\) is therefore zero on that
majority of choices of the other coordinates. It too has total
degree \(O(bd)\) and is identically zero by the root bound. Thus each
fitted \(A_j\) depends only on block \(j\). Evaluate \eqref{eq:division}
on triples of variable indices: its right-hand side is zero there, and
Section~\ref{sec:digits} now gives one Boolean assignment satisfying
all clauses.
\end{proof}

This establishes what the lattice must let us recover: small sets of local
polynomial tuples, with at least one set nonempty and little disagreement on
each restriction. We next construct a shorter way to specify these tuples.

\section{Agreement of Linear Functionals on Subspaces}\label{sec:subspaces}
Lemma~\ref{th:polydecode} recovers the bits of a satisfying assignment
from sets of admissible polynomial tuples on the coordinate slices. At least one table
must be nonempty, and the sets must meet the lemma's bounds on
collisions and on discrepancies between adjacent tables.
It remains to obtain those sets from a polynomial-size lattice. An
integer entry for every entire tuple would require us to enumerate all
coefficient arrays. Section~\ref{sec:wires} first turns the arithmetic
tests into predicates on at most three circuit wires. Section~\ref{sec:spaces}
chooses subspaces that retain the measurements needed by each predicate.
Sections~\ref{sec:scollisions} and~\ref{sec:commonset} show that small
sets of answers agreeing on intersections come from a common set of long
labels, up to a controlled error.

\subsection{Expressing the Polynomial Constraints as Circuit Constraints}\label{sec:wires}
The input to the circuit on a slice is the coefficient array of its
polynomial tuple. Each coefficient in \(\F_p\) is written in binary
using its representative in \([0,p-1]\), with the same bit length and
ordering for every possible tuple on that slice. The circuit is
deterministic and its gates have at most two inputs. It checks that the encoding is canonical and the
polynomial label admissible, and computes each restriction required from that slice
(the polynomial on each incident line or point). At points the coefficients
of the known polynomials \(g,E_{1j},S_\sigma\) after substitution are
constants of the circuit, precomputed from the formula. We count
these operations in Section~\ref{sec:parameters}.

The new \emph{circuit label} consists of the input bits and the
values on the wires, including the acceptance bit and the output bits. All slices use one common length \(D_0\), the
maximum needed; any unused positions must be zero. The validity of
a circuit label can now be checked a few coordinates at a time.
For instance, for an AND gate with inputs in positions \(i,j\) and
output in position \(k\), the three bits must belong to
\(\{(0,0,0),(0,1,0),(1,0,0),(1,1,1)\}\).
A valid string satisfies every gate's truth table, has acceptance bit one,
and has zeros in all padding positions. An admissible polynomial label has a
unique admissible circuit label above it: the inputs determine every
subsequent gate output. Conversely, the input bits of an admissible circuit
label encode an admissible polynomial label, and its output bits are the
actual evaluations. This uniqueness matters: later we will discard
the wires without losing any distinct admissible labels in one table.

To shorten these labels we regard each bit as an element of a
second prime field \(\F_q\). A unary test requires each value to be zero
or one. The polynomial arithmetic is still performed modulo \(p\) by the
Boolean circuit; we are not identifying \(\F_p\) with a subfield of
\(\F_q\). On an incidence, the two projection maps now simply select
the parent's computed output bits and the child's input bits,
respectively. Selection of coordinates is linear over \(\F_q\).

This gives the class of table systems that we will shorten. For a
\emph{system of label length \(D\)}, every table has label set
\(\F_q^D\). There are two kinds of constraints.
\begin{itemize}
\item A comparison specifies two tables and two linear maps, one from each table's label space
to a common vector space of dimension at most \(D\). It equates the
two weighted counts for each possible image. For a table with
weights \(z_{v,\sigma}\), the count at the image \(y\) under map \(f\)
is \(\sum_{\sigma:f(\sigma)=y} z_{v,\sigma}\), as in \eqref{eq:warmhist}.
\item A local constraint specifies one table, \(j\le3\) scalar linear
forms on its labels, and a \emph{predicate}, that is, a test that
specifies which \(j\)-tuples of their values are allowed. It sets the
entry of every label failing the test to zero.
\end{itemize}
A wire position is a scalar linear form, so the polynomial constraints fit this
definition with \(D=D_0\). More general linear forms will arise as
the coordinates change. Suppose now that several entries in each table are marked.
The \emph{error} of a comparison is the number of images for which
the two parities differ. For a local constraint it is the number of
marked labels that fail its predicate. For example, a marked label
giving the bits \((1,1,0)\) contributes one to the error at the AND
gate, whatever the other wires say.

\subsection{Subspaces That Retain the Required Measurements}\label{sec:spaces}
A label of length \(D\) has \(q^D\) possibilities. A label of
length \(D-t\) would give only \(q^{D-t}\), but omitting \(t\) fixed
coordinates could omit exactly the wire a gate checks. Instead, we
use a family of shorter descriptions. We need two properties: a
description used for a particular constraint must determine the few scalar
values tested by that constraint, and the descriptions at different indices
must be comparable on the information they share.

To describe all linear measurements of a label at once, let
\(V=\F_q[X]_{<D}\), the space of polynomials of degree less than \(D\)
in an indeterminate \(X\). A vector \(\vv x=(x_0,\ldots,x_{D-1})^{\mathsf T}\)
defines the linear functional \(\varphi\in V^*\) given by
\[
                  \varphi\Big(\sum_{i=0}^{D-1} h_i X^i\Big)
                               =\sum_{i=0}^{D-1}h_i x_i .
\]
Here \(V^*\) is the vector space of linear maps from \(V\) to \(\F_q\).
Thus the polynomial \(h=\sum_i h_iX^i\) specifies a measurement,
and the label \(\varphi\) supplies its answer \(\sum_i h_ix_i\). To keep only the measurements in a subspace \(W\subseteq V\)
is to store the restriction \(\varphi|_W\). A basis for \(W\) then
gives a label of length \(\dim W\). For a \emph{set} \(P\) of
functionals, \(P|_W\) denotes the pushforward modulo two from
Section~\ref{sec:parities}. A restriction belongs to \(P|_W\) exactly
when an odd number of members of \(P\) have that restriction.

For an integer \(t\ge1\) with \(3t<D<q\) and an index \(a\in\F_q\),
the subspace \(U_a\) consists of the polynomials in \(V\) divisible
by \((X-a)^t\). This space has dimension \(D-t\). This
choice gives explicit intersections, and, as we show below, lets us
estimate collisions by the same derivatives used for polynomial restrictions.
These are the subspaces in the multiplicity-code construction of
Guruswami and Kopparty \cite{gk}. Here
the objects we must distinguish are \emph{functionals} restricted to
these subspaces. For each set \(S\subset\F_q\) of at most three indices put
\[
       g_S(X)=\prod_{a\in S}(X-a)^t,\qquad
       U_S=g_S(X)\F_q[X]_{<D-t|S|}.
\]
For distinct indices the factors are coprime, so \(U_S\) is the
intersection of the corresponding \(U_a\)'s; \(U_\varnothing=V\).
Write \(U_{ab}\) for \(U_{\{a,b\}}\), and similarly for three indices.

For the AND gate with inputs \(x_i,x_j\) and output \(x_k\),
a single table must give us all three values
\[
            \varphi(X^i),\qquad\varphi(X^j),\qquad\varphi(X^k).
\]
The measurements for this gate span \(G=\langle X^i,X^j,X^k\rangle\).
For any local predicate, the space \(G\) spanned by its measurements
has dimension at most three. A comparison between a plane and a line
may compare all the bits of a polynomial tuple. Section~\ref{sec:alphabet} handles it by writing each
linear projection map as a sequence of updates, each requiring just one
extra measurement. For now fix any such \(G\). In place of \(U_a\) use
\(W_a=U_a+G\). A functional on \(W_a\) then specifies both its
restriction to \(U_a\) and all the required values on \(G\), and
\(\dim W_a\le D-t+3\). Take \(G=0\) when no particular measurements
are required. Two labels on \(W_a,W_b\) are compared by their
restrictions to the \emph{full} intersection \(W_a\cap W_b\).

\paragraph{Extending Two Functionals from Their Intersection.}
For distinct \(a,b,c\),
\begin{equation}\label{eq:span}
 W_a+W_b=V,\qquad (W_a\cap W_c)+(W_b\cap W_c)=W_c.
\end{equation}
Indeed \(U_a\cap U_b\cap U_c=U_{abc}\) has codimension \(3t\) by
coprimality. If \(U^\perp\) denotes the functionals vanishing on \(U\),
the three \(t\)-dimensional annihilators \(U_a^\perp,U_b^\perp,U_c^\perp\)
are therefore in direct sum. So are their subspaces \(W_a^\perp,
W_b^\perp,W_c^\perp\). This gives the first identity.

For the second,
the intersection of \(W_a^\perp+W_c^\perp\) and
\(W_b^\perp+W_c^\perp\) is exactly \(W_c^\perp\); take annihilators
again. Here we used the finite-dimensional identity
\((E\cap F)^\perp=E^\perp+F^\perp\), which follows by inclusion and
counting dimensions. In particular agreeing functionals on \(W_a,W_b\)
have a unique extension to \(V\): evaluate on a sum by adding the two
values, which is well defined by agreement on the intersection.
The second identity then determines whether a third label is the
restriction of this extension: its values on its overlaps with the
first two suffice. For \emph{sets},
we must also know how often distinct labels give the same restriction.

\subsection{Counting Collisions on Intersections}\label{sec:scollisions}
Suppose the sets to be recovered have size at most \(M\ge1\).
We use an integer \(A\ge1\) with \(2M\le q^A\), so the same bound
also covers the symmetric difference of two such sets. Consider a set \(S\)
of at most two different indices, and put \(m=D-t|S|\).
To reuse the derivative bound, we need a polynomial whose derivatives
at the new index \(a\) give the values of a functional on the
smaller intersection. Powers of \(X-a\) give a basis there after
the factors already in \(g_S\) are included. With this in mind,
encode a functional \(\varphi\in U_S^*\) by the univariate polynomial
\[
              P_\varphi(Z)=\varphi\bigl(g_S(X)(X-Z)^{m-1}\bigr),
\]
where \(\varphi\) is applied to the coefficient of each power of \(Z\).
The coefficients give, up to nonzero binomial factors, its values on
the basis \(g_S X^i,\ 0\le i<m\); the factors are nonzero since \(m<q\).
Thus distinct functionals give distinct polynomials of degree \(<m\).
At an additional index \(a\notin S\), the derivatives of orders
\(i=0,\ldots,m-t-1\) give, up to nonzero factors, the values of
\(\varphi\) on \(g_S(X)(X-a)^{m-1-i}\). These form a basis of
\(U_{S\cup\{a\}}\): after the common factor \(g_S(X)(X-a)^t\)
is removed, the remaining powers run from \(0\) to \(m-t-1\).
So two labels give the same restriction if and only if their
\((m-t)\)-jets at \(a\) agree.

This identification is the second use of the multiplicity-code
argument. Apply Lemma~\ref{th:jet} with field size \(Q=q\), degree bound
\(m\), jet length \(h=m-t\), and at most \(q^A\) distinct polynomials.
Thus the estimate applies to every set of at most \(2M\) functionals.
Since \(h\ge D-3t\), the expected fraction of colliding labels for a uniform
\(a\in\F_q\setminus S\) is at most
\begin{equation}\label{eq:mu}
 \mu=\frac{2q}{q-2}(1+D^2)\,q^{-1+(A+1)/(D-3t+1)},
\end{equation}
provided this expression is at most \(1/10\). Indeed,
\((1+hm)l\le(1+D^2)q^{(A+1)/(D-3t+1)}<q\) in this case,
as required in the lemma. Conditioning on the exclusion of at
most two old indices costs at most \(q/(q-2)\).

We also need the estimate when measurements in \(G\) have been
retained. In a set of labels on \(W_c\), group the labels by their
restriction to \(G\). Within a group, distinct labels restrict
distinctly to \(U_c\), since \(W_c=U_c+G\). Labels in different
groups cannot collide on \(W_c\cap W_a\), which contains \(G\);
within one group a collision there implies a collision on \(U_{ca}\).
Summing the bounds for the groups gives the same fraction of colliding labels
\(\mu\), for every fixed \(c\) and a uniform \(a\ne c\).

For a uniform ordered pair of additional, distinct indices \(a,b\ne c\),
the expected number of original labels colliding on the triple
intersection \(W_c\cap W_a\cap W_b\) is at most \(4\mu\) times
the original set size. To see this, work in a group with fixed
restriction to \(G\), and first restrict to \(U_{ca}\), then to
\(U_{cab}\). At each step apply the estimate to the \emph{distinct}
inputs at that step: the expected loss of distinct images is at most
\(\mu\) times the original group size. Twice the sum of the two deficits therefore bounds the number of original colliding labels. A collision on the full
triple intersection implies one in its \(U_{cab}\) restriction and in
the same group. No assumption about \(G\cap U_c\) was made.

\subsection{Constructing One Set for All the Subspaces}\label{sec:commonset}
In a short table, one label is a tuple of answers to linear measurements
of the old, long label. Let \(H_a\) be the set of marked labels at index
\(a\), each read as a functional on \(W_a\). Their restrictions to the pairwise intersections need only
approximately agree. We want \emph{one} set \(P\subseteq V^*\) of functionals on \(V\)
whose pushforward to each \(W_a\) accounts for \(H_a\). Constructing a different
set for each pair would not give a set to use in the next step.
Agreement tests for direct products likewise ask when local answers on
overlapping domains are restrictions of one global answer \cite{dg}.
Dinur, Filmus and Harsha prove such a conclusion for ensembles of
local functions on subsets by testing their common restrictions
\cite{dfh-agreement}. Here the answers are sets of functionals and comparisons on overlaps
take parity. The distinction between average error and error at every index matters
here. A short vector might put all its odd entries in one table. A
bound only on the average could lose every one of those entries.
The lemma below therefore uses the same set \(P\) at \emph{every}
index.
\begin{lemma}[Reconstructing a Set of Linear Functionals]\label{th:extensions}
Let \(H_a\subset W_a^*\) have size at most \(M\). Suppose their
pushforwards modulo two on every pair intersection have distance at most \(e\),
and \eqref{eq:mu} is at most \(1/10\). Then some set \(P\subset V^*\),
of size at most \(M\), satisfies
\[
                       \Delta(P|_{W_c},H_c)\le64(\mu M+e)
                          \qquad\text{for every } c.
\]
\end{lemma}
\begin{proof}
\emph{Match on Two Subspaces.}
On a point or line, the smaller slice contributed its entire polynomial tuple. Here both sides can
lose information when they restrict to the intersection. Between
\(H_a,H_b\), match only singleton fibers on both sides with
the same intersection label. This is a partial bijection. If \(u_{a|b}\)
is the number unmatched on side \(a\), it is bounded by the sum of
the two counts of colliding labels plus \(e\): a surviving unmatched singleton
either encounters a nonsingleton or a discrepancy. Thus for a uniform
distinct ordered pair \(\mathbb E u_{a|b}\le2\mu M+e\).
By \eqref{eq:span} each matched pair has a unique extension.
Together these extensions form a set \(P_{ab}\) on \(V\). Its size is \(|H_a|-u_{a|b}\); its two projections are
injective onto the matched labels.

\emph{Check the Match on a Third Subspace.}
For a third index \(c\), follow both ends of each matched pair to \(H_c\).
If both matches exist, their images agree on the triple intersection.
Unless the first image collides there, these images must be the same.
By the second identity of \eqref{eq:span}, that image is the restriction
of the extension to \emph{all} of \(W_c\). Hence all but at most
\(f=u_{a|c}+u_{b|c}+w_c^{ab}\) extensions match distinct elements of
\(H_c\), where \(w_c^{ab}\) counts its labels that collide on the triple intersection. Indeed each leg
is injective, so no failed label is charged twice along a leg.
Cancel the matching contributions in the symmetric difference to get
\[
        \Delta(P_{ab}|_{W_c},H_c)\le |H_c|-|P_{ab}|+2f .
\]
This also counts any \(H_c\)-labels missed by \emph{all} extensions.

For a uniform distinct triple, \(\mathbb E|H_c|=\mathbb E|H_a|\),
and \(\mathbb E w_c^{ab}\le4\mu M\). The mean distance is therefore
at most \(18\mu M+5e\). At \(c=a,b\) it is just the respective
unmatched count. Including these two cases and averaging first over
the pair, we can fix one \(P=P_{ab}\) with mean distance at most
\(18\mu M+5e\) over \emph{all} \(c\).

\emph{Pass from Mean Agreement to Agreement at Each Index.}
Fix any \(c\). Restrict \(P|_{W_c}\mathbin{\triangle}H_c\), whose size
is at most \(2M\), to the intersection with a uniform \(W_z,\ z\ne c\).
At least a \(1-\mu\) fraction survives on average by the singleton bound.
To bound that same distance from above, pass through the restriction of
\(H_z\) on \(W_c\cap W_z\). Its distance from the restriction of \(H_c\)
is at most \(e\), and its distance from the restriction of \(P\) is at
most \(\Delta(P|_{W_z},H_z)\), since restriction cannot increase
symmetric difference.
Thus
\[
 (1-\mu)\Delta(P|_{W_c},H_c)\le
       \frac{q}{q-1}(18\mu M+5e)+e \le (1-\mu)64(\mu M+e).
\]
The same pair now works at every index, including its own two indices.
\end{proof}

There is a complementary way to compare two sets already on the full
space. If \(P,P'\subset V^*\) have sizes at most \(M\) and
\(\Delta(P|_{U_a},P'|_{U_a})\le z\) for every \(a\), then
\begin{equation}\label{eq:separation}
                           \Delta(P,P')\le z/(1-\mu).
\end{equation}
Indeed, at most a \(\mu\) fraction of the members of \(P\triangle P'\)
collide when restricted to a uniform \(U_a\), in expectation; the
others survive in the pushforward modulo two. This is the case \(S=\varnothing\)
of the bound preceding \eqref{eq:mu}. We will use \eqref{eq:separation}
to compare sets recovered from two different families of smaller tables.

\section{Reducing the Alphabet of a Constraint System}\label{sec:alphabet}
We next give the replacement used by the algorithm. The input is the
system of Section~\ref{sec:wires}, or any system of the same type:
tables with labels in \(\F_q^D\), comparisons of two linear maps,
and predicates on at most three scalar linear forms. The output must
have those same kinds of constraints, so that the replacement can be applied
again. Write \(S\) for the total number of input tables and constraints.
A \emph{consistent choice} selects one label in each table, passes
every local predicate there, and gives equal images at every comparison.

In PCP composition, alphabet reduction allows a verifier to check a
long answer by asking for shorter pieces \cite{dinur-pcp}. In the
composition of Dinur and Harsha, the inner verifier can also decode
the symbol requested by the outer verifier \cite{dh-composition}.
Here we must recover whole sets of old answers and their images modulo two. Our
shortening step needs two soundness guarantees. We must bound the
errors in the recovered tables. We must also prevent all the
recovered sets from being empty: an error bound alone is satisfied by
empty sets. We track the \emph{largest} list size, because a nonzero
integer vector after division may have odd entries in just one of the new tables.
List size counts the entries marked in a table, even when their
integer weights sum to zero.
Dinur's recursive construction for \(\mathrm{SVP}_\infty\) likewise
had to recover a nonzero parent whenever a descendant was nonzero
\cite[Lem.~5]{dinur-infty}. Here we bound how much list size can be lost
at each replacement. The proof below constructs one replacement and
uses Section~\ref{sec:commonset} to bound both losses.
Section~\ref{sec:parameters} will specify how often to repeat it.
\begin{lemma}[One Step of Alphabet Reduction]\label{th:alphabet}
For \(t,D,q\) as in Section~\ref{sec:subspaces}, a system of label length \(D\)
can be replaced by one of label length \(D'=D-t+3\) with at most
\(Cq^2(D+1)^2 S\) tables and constraints, for an absolute constant \(C\).
A consistent choice extends to a consistent choice in the replacement.
Conversely, suppose the new tables carry sets of size at most \(M\),
with every constraint of error at most \(e\). Under the list-size and collision
hypotheses of Lemma~\ref{th:extensions}, the old tables admit sets of size
at most \(M\), with every error at most
\[
                         E=C(D+1)^2(e+\mu M).
\]
The largest old set has size at least the largest new size minus \(E\).
In particular the length strictly decreases when \(t>3\), as it will
in the application. The description is constructible in polynomial time in \(S,q,D\)
and the lengths of the supplied predicates, without enumerating
\(\F_q^D\).
\end{lemma}
\begin{proof}
We first factor the long projection maps. We then build the shorter
tables, recover sets for the old constraints, and bound the decrease in
the size of the largest marked set.

\emph{1. Express Each Comparison as a Chain of Simple Linear Maps.}
A general linear map may depend on all \(D\) entries at once. The useful
special case is an update \(T(\vv{x})=\vv{x}+\ell(\vv{x})\vv{v}\), for a fixed vector \(\vv{v}\)
and a scalar linear form \(\ell\): in addition to a restriction of
\(\vv{x}\), the restriction of \(T(\vv{x})\) needs just the one value \(\ell(\vv{x})\).

Padding each output with zeros gives a square linear map \(\mat{A}:\F_q^D\to\F_q^D\). We can express \(\mat{A}\) as a product
of \(O((D+1)^2)\) such updates. Row and column operations reduce
\(\mat{A}\) to a diagonal of zeros and ones: pivot on a nonzero entry,
scale it to one, clear its row and column, and repeat. The matrix of
each elementary operation, and of its inverse, has the required form
(for an interchange of coordinates \(i,j\), take \(\vv{v}=\vv{e}_i-\vv{e}_j\) and
\(\ell(\vv{x})=x_j-x_i\), where \(\vv{e}_i,\vv{e}_j\) are standard basis vectors).
For the resulting diagonal matrix, set each unwanted
coordinate to zero in a separate update. For instance, to erase
\(x_i\), take \(\ell(\vv{x})=x_i\) and \(\vv{v}=-\vv{e}_i\).
This also shows why the construction allows noninvertible updates. Reversing the
invertible operations on either side therefore gives the desired
product even when \(\mat{A}\) is singular.
Each side of the comparison now starts at its original input table
and has one intermediate table for the result of each update. An
identity comparison equates the two final tables. For a single choice
of label, all intermediate values are its images along the chain.

\emph{2. Specify the Shorter Tables and Their Constraints.}
Each original or intermediate table has one table on \(U_a^*\)
for each \(a\in\F_q\). We call these its \emph{base family} and compare
each pair by restriction to \(U_a\cap U_b\). In addition, each
predicate or update will have its own family that retains the
measurements used by that constraint.

For a predicate, let \(G\) be the span of its at most three forms.
The tables for this predicate use \(W_a^*=(U_a+G)^*\). Each pair
is compared on \(W_a\cap W_b\). Each table also compares its
restriction to \(U_a\) with the base input table at the same \(a\).
Since the required forms belong to \(G\), the predicate can be
checked at every one of the new tables.

An update from an input table to an output table uses the same
augmented family on the input, this time with
\(G=\langle\ell\rangle\). In the identification of Section~\ref{sec:spaces},
\(\ell\in V,\ \vv{v}\in V^*\) and \(T\varphi=\varphi+\varphi(\ell)\vv{v}\).
The comparison with the output's base table at index \(a\) uses the linear map
\[
          W_a^*\longrightarrow U_a^*,\qquad
          \psi\longmapsto\psi|_{U_a}+\psi(\ell)\vv{v}|_{U_a}.
\]
This uses only the available label \(\psi\); if
\(\psi=\varphi|_{W_a}\) its image is exactly \((T\varphi)|_{U_a}\).
An identity comparison equates the two base tables at every \(a\). All these comparisons use linear maps, and every consistent choice
extends by taking restrictions.

Gaussian elimination gives a basis for each space.
The child spaces have dimension between \(D-t\) and \(D'=D-t+3\);
we pad the remaining positions with zeros. A single local constraint requires
the at most three padding positions to be zero. All projection maps ignore
these positions. Bases for the intersection spaces and all the projection
matrices are computed by solving linear systems of dimension \(O(D)\).
Their output dimensions are at most \(D'\). There are
\(O((D+1)^2 S)\) families, each with \(q\) tables and \(O(q^2)\)
constraints. The construction never enumerates the \(q^D\) original labels.

\emph{3. Recover Sets for the Original Constraints.}
Suppose the sets in the shorter tables meet the hypotheses of the lemma.
We first discard any label with nonzero padding. Its table loses at
most \(e\) labels by the padding constraint, so each comparison now has
error at most \(3e\) (its former error and two deletions); other local
constraint errors cannot increase. By Lemma~\ref{th:extensions}, for each family
there is a subset of \(V^*\) of size at most \(M\) whose restriction at
each index is within \(g=64(\mu M+3e)\) of the set in that table.

Let \(X\) be the set recovered from the base input family and
\(Y\) the one from an augmented family for a constraint on that input.
On each \(U_a\), the two recovered sets have distance at most
\(g+3e+g\): pass from \(Y\) to its shorter table, compare to the
base table, and pass back to \(X\). By \eqref{eq:separation},
\[
                          \Delta(X,Y)\le (2g+3e)/(1-\mu).
\]

For a predicate, let \(Y_{\rm bad}\subseteq Y\) be the labels that
violate it. Whether a label is bad is determined on \(G\subseteq W_a\),
so good and bad labels never have the same \(W_a\)-restriction. Thus
\(Y_{\rm bad}|_{W_a}\) is exactly the bad part of \(Y|_{W_a}\).
It has size at most \(g+e\) because the actual shorter table differs
from \(Y|_{W_a}\) by at most \(g\) and has at most \(e\) bad labels.
On the other hand, at least \((1-\mu)|Y_{\rm bad}|\) restrictions
survive on average: even on \(U_a\) this many have singleton fibers
in expectation. This bounds the number of bad labels in \(Y\), and
adding \(\Delta(X,Y)\) bounds the number in \(X\) by \(O(g+e)\).

For an update, let \(Z\) be the set recovered from the base
output family. On every \(U_a\) the distance between \(T_*Y\) and
\(Z\) is at most \(2g+3e\), by the second comparison and the displayed
formula for the image. Apply \eqref{eq:separation} to these two sets
and use that a pushforward modulo two cannot increase \(\Delta(X,Y)\). We obtain
\(\Delta(T_*X,Z)=O(g+e)\). The same argument without \(T\) handles
an identity comparison. Adding these bounds along both chains for
one original comparison gives error \(O((D+1)^2(g+e))\), as claimed.

\emph{4. Trace the Largest List Back to a Source Table.}
Consider a new table of maximum list size. Deleting invalid padding cost
at most \(e\); its family's recovered set has size at least the
remaining size minus \(g\), since restriction cannot increase size.
If this is an augmented family, move to the base input family,
losing at most \(\Delta(X,Y)\) labels in size. If the table so reached
is intermediate, trace its chain backwards to an original source.
At each step \(|X|\ge |T_*X|\ge |Z|-O(g+e)\). There are only
\(O((D+1)^2)\) steps. Increasing the same absolute constant \(C\)
therefore bounds the total loss by \(E\), regardless of which new
table was largest.
\end{proof}

\section{The Reduction and the Euclidean Gap}\label{sec:parameters}
It remains to choose the two fields and the number of alphabet reductions, and to
turn the final integer equations into a square basis. There are two
different sizes to track. Write \(\tau\) for the number of final
tables. A satisfying vector has one unit entry per table, so its
length is \(\sqrt\tau\) and we use \(r_0=\lceil\sqrt\tau\rceil\).
The dimension \(n\) counts all entries in all final tables. The
parameters must keep \(n\) polynomial in the formula length and allow
recovery from every set a vector of length at most
\(n^{1/2-\varepsilon}r_0\) can produce. We make the choices without
knowing the assignment or such a vector. Section~\ref{sec:sizes}
chooses the fields and decides when to stop shortening. Section~\ref{sec:basis}
constructs the lattice and its YES vector. Section~\ref{sec:soundness}
starts from a hypothetical short vector and reverses the replacements.
Throughout this section
asymptotic estimates are for \(b\to\infty\) with \(\varepsilon\)
fixed; unsubscripted logarithms in size estimates may be taken in base two.

\subsection{Choosing the Fields and Counting the Coordinates}\label{sec:sizes}
Choose a positive rational
\(\alpha\le\min(\varepsilon/40,1/100)\) and an integer \(L>30/\varepsilon\).
The first gives room in the exponents when shortening labels, and
\(L\) sets the upper bound on the set sizes for which we must control
collisions. To find the two prime fields deterministically, we use
the following elementary interval bound.
\begin{attributedlemma}[{\cite[pp.~194--198]{erdos}}]\label{th:prime}
For every sufficiently large integer \(x\), there is a prime \(p\)
with \(x<p\le2x\).
\end{attributedlemma}

\paragraph{The Evaluation Field and the Initial Label Length.}
Lemma~\ref{th:prime} lets the reduction use the first prime
\(b^{48}<p\le2b^{48}\). We take \(a_*=(L+10)d\) and
\(r=4(a_*+2)+1\). In particular,
\(r=O_\varepsilon(b)<p\) for large \(b\). For sets of at most
\(p^{a_*}\) polynomial labels we claim that the expected fraction of colliding labels
in any free direction is at most \(b^{-20}\). Indeed there are
\(3+11d=O(b)\) components. In a plane-to-line restriction the vector
\(\vv f_i\) in Lemma~\ref{th:fold} lists \(O(b^2)\) polynomials in \(T\),
counting the powers of the remaining free variable; a line-to-point
step uses no more. Each has \(T\)-degree at most
\(B_*rd=O_\varepsilon(b^3)\). Packing in disjoint intervals takes
degree \(<P_0\) with \(P_0=O_\varepsilon(b^5)<p\). We have
\(r>4(a_*+2)\) and \((1+rP_0)p^{1/4}<p\), so
Lemma~\ref{th:fold} with \(\kappa=a_*\) bounds the fraction by
\(O_\varepsilon(b^7p^{-3/4})\le b^{-20}\).

We can now count the wires in the circuits of Section~\ref{sec:wires}
(the part stored at a slice, not the work of reading the input formula).
At a point, the known specializations of \(g,E_{1j},S_\sigma\) have
\(T\)-degree \(O(brd)\). The algorithm precomputes them in
\(\poly(s,b)\) time at that point by processing the input clauses;
the point circuit needs only the resulting coefficient arrays.

At any slice there are \(O(b)\) components with at most \((B_*+1)^2\)
free monomials per component and \(O(B_*rd+1)\) coefficients in \(T\)
per monomial. Each coefficient uses \(O(\log p)\) bits. Ordinary
binary arithmetic implements addition and multiplication modulo
\(p\), hence polynomial evaluation, coefficient comparison, and
the validity tests in a number of gates polynomial in \(b\). A plane
has \(2p\) immediate lines and a line has \(p\) points, so computing
all restrictions at once still uses only \(b^{O_\varepsilon(1)}\) gates.
Thus the maximum circuit label length \(D_0\) and the number of local
constraints at any one table are \(b^{O_\varepsilon(1)}\). There are
\(p^d\) points, \(d p^{d-1}\) coordinate lines, and
\(\binom d2p^{d-2}\) coordinate planes; the total number of initial
tables and constraints is \(p^{d+o(d)}\).

\paragraph{The Field for Alphabet Reduction.}
We will need the collision estimate at every replacement to remain
small even after adding the recovery errors from all replacements.
This favors a large \(q\). On the other hand, each family compares
pairs among \(q\) tables, so increasing \(q\) also increases the
number of constraints at every step. The choice below meets both requirements.
Set \(u=\lceil\log_2(b+2)\rceil\) and choose, again by
Lemma~\ref{th:prime}, a prime \(2^{u^5}<q\le2^{u^5+1}\).
Let \(A\) be the least integer with \(q^A\ge p^{Ld}\);
equivalently \(A=\lceil Ld\log_q p\rceil\). Here \(p^{Ld}\) bounds
the sets to which we will apply the collision estimate, including
symmetric differences. Thus \(A\) counts how many base-\(q\) digits
suffice to index the candidate set. Two further requirements guide
the stopping point: the final alphabet must be small enough to list,
and the \(D-3t\) measurements left on a triple intersection must still
distinguish most candidates. Section~\ref{sec:soundness} verifies the size bound by
bounding the list size of each individual set separately. The construction can find both primes
by trial division and \(A\) by integer comparisons. We have
\(A\to\infty\), \(q>D_0\) eventually, and
\(\log q=O((\log b)^5)=o(d\log p)\).

Starting at \(D=D_0\), while \(D>(1+4\alpha)A\) apply
Lemma~\ref{th:alphabet} with \(t=\lfloor\alpha D/8\rfloor\);
replace \(D\) by the new length \(D-t+3\). For sufficiently large
\(b\) each active \(D\) is large, \(1\le t\), \(3t<D<q\), and
\(D-t+3\le(1-\alpha/20)D\). The slack at the stopping point ensures
that even after three intersections the exponent in the collision
bound \eqref{eq:mu} is small:
\[
       D-3t\ge(1-3\alpha/8)D\ge(1+3\alpha)A.
\]
In \eqref{eq:mu}, \((A+1)/(D-3t+1)\le1-2\alpha\) for large \(b\);
indeed \((1-2\alpha)(1+3\alpha)>1\). Since \(D\le D_0\) is
polynomial in \(b\), the displayed bound for \(\mu\) is at most
\(q^{-\alpha}\). There are \(J=O_\varepsilon(\log b)\) steps; the
final label length \(D_f\) satisfies \(D_f\le(1+4\alpha)A\).

Write \(S_f\) for the total number of tables and constraints in this final
system, and \(\tau\) for
the number of its tables. Each step multiplies the number of tables
and constraints by at most \(Cq^2(D_0+1)^2\). The logarithm of the whole
factor for \(J\) steps is \(O_\varepsilon((\log b)^6)=o(d\log p)\).
Thus for large \(b\),
\begin{equation}\label{eq:size}
     \tau\le S_f\le p^{2d},\qquad
     n:=\tau q^{D_f}\le p^{[\,2+L(1+5\alpha)\,]d}.
\end{equation}
For the second inequality use \(A\le Ld\log_q p+1\); the factor
\(q^{1+4\alpha}\) from rounding is eventually at most \(p^{L\alpha d}\).
Here \(n\) counts \emph{all} final entries, including those forced to zero.

\paragraph{Writing the Equations.}
Only at this last stage does the reduction enumerate all possible
labels. The integer matrix \(\mat H\) of the resulting equations has
one column for each entry in a final table. For a comparison with maps \(f\) and \(g\), the row for an image
\(y\) adds the entries with \(f(\sigma)=y\) in the first table and
subtracts those with \(g(\rho)=y\) in the second. A forbidden label
needs just a row with a single one in its column. Thus each
comparison or local constraint uses at most \(q^{D_f}\) rows. Hence \(\mat{H}\) has \(n\) columns and at most \(S_fq^{D_f}\)
rows; all its entries have magnitude at most two. Each predicate in
the construction is a fixed test, such as a gate relation or a zero
test, on at most three scalar values. All preceding descriptions and
linear maps are constructed by finite-field arithmetic, without
enumerating the larger tables. Since
\((b-1)\log(b-1)<\log(s+2)\), we have \(d\log p=O(\log(s+2))\).
By \eqref{eq:size} the number of entries, and by the same estimate the
number of rows, are polynomial in \(s+2\) for fixed \(\varepsilon\).
Also \(q=2^{o(d\log p)}\), so trial division for the two primes fits
this time bound. Constructing all descriptions, precomputing the
known coefficients from the formula, and writing the dense matrix
therefore take \((s+2)^{O_\varepsilon(1)}\) bit operations.

\subsection{The Output Basis and Completeness}\label{sec:basis}
Our equations describe integer solutions \(\mat{H}\vv{x}=\vv 0\); the problem asks
instead for a \emph{square basis}. We want a matrix that fixes every
solution \(\vv{x}\) and sends each integer \(\vv{x}\) with \(\mat{H}\vv{x}\ne\vv 0\) past the
larger decision radius. A binary linear code \(C\) illustrates the problem
with passing directly from a nearest-codeword reduction to SVP.
The usual lattice \(\{\vv{y}\in\Z^n:\vv{y}\bmod 2\in C\}\) contains \(2\vv{e}_i\)
for every coordinate \(i\), whatever the distance to a prescribed
target \cite[Sect.~8]{song}. This is why we keep the equations exact
over \(\Z\) when we form the basis. Set \(r_0=\lceil\sqrt{\tau}\rceil\), put
\(C_0=4n+1\), and output
\[
                         \mat{B}=\mat{I}_n+C_0\mat{H}^{\mathsf T}\mat{H} .
\]
This matrix is positive definite. Thus its \(n\) columns form a basis
of an \(n\)-dimensional lattice, with \(n\) given by \eqref{eq:size}.
Its entries have polynomial bit length and integer matrix multiplication
takes polynomial bit time. If \(\mat{H}\vv{x}=\vv 0\), then \(\mat{B}\vv{x}=\vv{x}\). If \(\mat{H}\vv{x}\ne\vv 0\),
the integer vector \(\mat{H}^{\mathsf T}\mat{H}\vv{x}\) is nonzero because its scalar
product with \(\vv{x}\) equals \(\|\mat{H}\vv{x}\|_2^2>0\). Hence
\[
 \|\mat{B}\vv{x}\|_2^2=\|\vv{x}\|_2^2+2C_0\|\mat{H}\vv{x}\|_2^2+
                 C_0^2\|\mat{H}^{\mathsf T}\mat{H}\vv{x}\|_2^2\ge C_0^2 .
\]
As \(\tau\le n\), we have \(r_0 n^{1/2-\varepsilon}\le2n<C_0\).
In particular, every lattice vector \(\mat{B}\vv{x}\) of length at most
\(r_0 n^{1/2-\varepsilon}\) equals \(\vv{x}\) and has \(\mat{H}\vv{x}=\vv 0\).

\paragraph{Completeness.}
A satisfying assignment supplies one admissible polynomial label per slice,
with exact agreement by Section~\ref{sec:nodes}. Computing each
circuit's wire values gives a consistent choice in the initial
system. The forward implication of Lemma~\ref{th:alphabet} extends
this choice through every replacement. With the chosen entry of each final table set to one and the others
to zero, the resulting vector \(\vv{x}\) has \(\mat{H}\vv{x}=\vv 0\)
and length \(\sqrt{\tau}\). There is at least one table, so \(\mat{B}\vv{x}=\vv{x}\ne\vv 0\)
and \(\lambda_1(\mat{B})\le r_0\).

\subsection{Soundness}\label{sec:soundness}
Suppose \(\vv 0\ne \mat{B}\vv{x}\) has length at most \(r_0 n^{1/2-\varepsilon}\).
We show that the formula is satisfiable. The basis calculation gives
\(\mat{B}\vv{x}=\vv{x},\ \mat{H}\vv{x}=\vv 0\). After division by the largest common power of two, we mark the
odd entries as in Section~\ref{sec:odd}. These sets satisfy every final constraint with zero error. Their maximum list size \(M\)
obeys
\begin{equation}\label{eq:listsize}
  0<M\le 4\tau n^{1-2\varepsilon},\qquad
  8M\le p^{Ld}\le q^A .
\end{equation}
The first inequality uses that each occupied entry cost at least one
in \(\|\vv{x}\|_2^2\). For the second, the exponent of \(p^d\) in the
upper bound on \(\tau n^{1-2\varepsilon}\) from \eqref{eq:size}
falls below \(L\) by
\[
        L[2\varepsilon-5\alpha(1-2\varepsilon)]-4(1-\varepsilon)>0.
\]
The strict slack absorbs the constant factors. In particular, the
set-size bound for every use of Lemma~\ref{th:extensions} follows from
\(2M\le q^A\); it was not an assumption about the vector made by the
algorithm. All recovered sets will have size at most \(M<p^{a_*}\),
within the range of Lemma~\ref{th:fold}.

\paragraph{Recovering the Original Polynomial Labels.}
In each final table the odd-weight entries mark candidate labels.
Each such label is a tuple of measurement answers. Successive applications of Lemma~\ref{th:alphabet} in reverse
recover candidate lists for the longer tables. At each stage track
the largest error of any single constraint and the difference between \(M\)
and the largest current list size. Both quantities are initially
zero. If both are at most \(z\) on the shorter labels, both are at
most \(C'(D_0+1)^2(z+q^{-\alpha}M)\) on the longer labels, for
an absolute constant \(C'\ge1\). This uses both conclusions of
Lemma~\ref{th:alphabet}, with \(\mu\le q^{-\alpha}\). After \(J\)
stages, either quantity divided by \(M\) is bounded by
\[
                q^{-\alpha}[2C'(D_0+1)^2]^{J+1}.
\]
This tends to zero faster than \(b^{-m}\) for each fixed positive
\(m\): the logarithm of the displayed bound is
\(-\Omega_\varepsilon((\log b)^5)+O_\varepsilon((\log b)^2)\).

At the first round's input, each candidate label gives proposed
coefficient bits and values on the wires of the checking circuit.
We delete each label that violates a gate, an encoding condition, or a
padding constraint. There are only
\(b^{O_\varepsilon(1)}\) local constraints per table, so for large \(b\) the
total removed at any one table is at most \(b^{-30}M\). This increases
an incidence error by at most the two endpoint deletions. At this point the input bits alone specify the polynomial label.
By Section~\ref{sec:wires} this operation is injective on admissible
circuit labels, and each permitted projection is the required polynomial restriction.
Consequently the maximum list size \(k\) among the polynomial tables is at least
\((1-o(1))M>0\), and the distance \(e\) on each incidence is
\(O(b^{-30})M\). The parameter choice in Section~\ref{sec:sizes}
gave \(\mu_{\rm eval}\le b^{-20}\), so
\(\mu_{\rm eval}+e/k\le 2b^{-20}\) for large \(b\). Our prime
\(p>b^{48}\) also exceeds \(128d(B_*+1)^2\). Thus
Lemma~\ref{th:polydecode} with \(c=2\) supplies a satisfying assignment.
By contraposition an unsatisfiable input has
\(\lambda_1(\mat{B})>r_0 n^{1/2-\varepsilon}\).

For the finite initial range of \(b\) not covered by these estimates,
the reduction decides the formula by enumeration and returns the
rank-one instance \(([1],1)\) for YES or \(([2],1)\) for NO. It also
returns the latter for an empty clause. At rank one the gap factor is
one, so these fixed outputs satisfy the required inequalities. The
cutoff depends only on the fixed \(\varepsilon\). This completes the
reduction from satisfiability.

Satisfiability of formulas with at most three literals per clause is
\(\NP\)-complete under deterministic polynomial-time many-one reductions
\cite[Main Theorem, problem 11]{karp}. Composing a reduction to
\(3\)-SAT with the map from the formula to \((\mat B,r_0)\) proves
Theorem~\ref{th:main}.

\section{The Gap in All \texorpdfstring{\(\ell_p\)}{lp} Norms}\label{sec:allnorms}
The proof of Theorem~\ref{th:allnorms} uses two features of the final
tables. A satisfying assignment selects one entry in each table.
For an unsatisfiable formula, the proof of Section~\ref{sec:soundness}
gives a lower bound on the number of occupied entries in any nonzero
integer solution. For \(p<2\) we can use this count directly. For
\(p>2\) we will spread each selected entry across its table and compare
the resulting lengths to the Euclidean lengths we already know.

\begin{proof}[Proof of Theorem~\ref{th:allnorms}]
The case \(p=2\) is Theorem~\ref{th:main}. Fix \(p\ne2\) and a
rational \(0<\delta<\varepsilon/4\). Run the construction of
Section~\ref{sec:parameters} with Euclidean exponent loss \(\delta\).
Write \(m\) for its dimension, reserving \(n\) for the dimension in
the new norm. Let \(\mat{H}\) be the final equation matrix, \(\tau\) the
number of tables and \(k\) the number of entries per table, so that
\(m=\tau k\) by \eqref{eq:size}. We consider the polynomial construction
first and handle the bounded cases at the end.

\paragraph{The Range \(1\le p<2\).}
For \(\vv{x}\in\Z^m\), let \(\operatorname{supp}(\vv{x})=\{i:x_i\ne0\}\).
If the formula is unsatisfiable, then
\begin{equation}\label{eq:kernelsupport}
   \vv 0\ne \vv{x}\in\Z^m,\quad \mat{H}\vv{x}=\vv 0
   \quad\Longrightarrow\quad
   |\operatorname{supp}(\vv{x})|>4\tau m^{1-2\delta}.
\end{equation}
To see this, divide \(\vv{x}\) by its largest common power of two. The
odd entries then satisfy every final constraint modulo two, and their maximum
list size \(M\) is positive and at most \(|\operatorname{supp}(\vv{x})|\).
If the support had size at most \(4\tau m^{1-2\delta}\), this would
give the first bound of \eqref{eq:listsize}. The parameter estimate there
gives the second bound, and the recovery argument from that point on
uses only the list size and the final constraints. It would recover a satisfying
assignment.

To allow for the larger \(\ell_p\) threshold, increase the coefficient
of \(\mat{H}^{\mathsf T}\mat{H}\). Take \(n=m\) and \(\mat{B}_p=\mat{I}_m+(4m^2+1)\mat{H}^{\mathsf T}\mat{H}\). A satisfying
assignment still gives an integer kernel vector with \(\tau\) entries
equal to one and all other entries zero. Its \(\ell_p\) length is
\(\tau^{1/p}\). For an unsatisfiable formula, each occupied entry of
an integer vector contributes at least one to \(\|\vv{x}\|_p^p\).
Thus \eqref{eq:kernelsupport} gives
\(\|\mat{B}_p\vv{x}\|_p=\|\vv{x}\|_p>\tau^{1/p}m^{(1-2\delta)/p}\) on the nonzero
kernel vectors. If \(\mat{H}\vv{x}\ne\vv 0\), the calculation in
Section~\ref{sec:basis} gives \(\|\mat{B}_p\vv{x}\|_p\ge\|\mat{B}_p\vv{x}\|_2\ge4m^2+1\).
This exceeds the same threshold since \(\tau\le m\) and \(p\ge1\).

\paragraph{The Range \(2<p\le\infty\).}
Here we want the satisfying vector to have the same absolute value
in every coordinate. Arora, Babai, Stern and Sweedyk used Hadamard
blocks for \(\ell_\infty\) \cite{abss}, as did Dinur
\cite[Sect.~4]{dinur-infty}. We used this transform for finite \(p>2\) in~\cite[Sect.~3.2]{hs}. In our
NO instance we already have a Euclidean lower bound on every nonzero
vector. The transform will let us carry that bound
to \(\ell_p\) while making every coordinate of the satisfying vector
have absolute value one. Let \(h\) be the least power of
two at least \(k\), and put \(n=\tau h\), so \(m\le n<2m\).
We pad each table to \(h\) coordinates. The old coordinates carry
the Euclidean lattice \(\mat{B}\Z^m\) from Section~\ref{sec:basis},
and each new coordinate carries the one-dimensional lattice \((4m+1)\Z\).
This gives a full-rank integer lattice in dimension \(n\). A vector
using a new coordinate has Euclidean length at least \(4m+1\).

Consequently, for an unsatisfiable formula every nonzero vector \(\vv{y}\)
of the padded lattice satisfies
\[
                     \|\vv{y}\|_2>\sqrt{\tau}\,m^{1/2-\delta}.
\]
For vectors with zero padding this is the soundness bound of
Section~\ref{sec:soundness} with \(r_0=\lceil\sqrt{\tau}\rceil\).

The same \(h\times h\) Hadamard matrix \(\mat W_h\) acts on each
padded table. In Sylvester's construction \cite{sylvester},
\(\mat{W}_1=[1]\) and \(\mat{W}_{2j}\) has block rows
\((\mat{W}_j,\mat{W}_j)\) and \((\mat{W}_j,-\mat{W}_j)\). Its entries are signs and
\(\mat{W}_h^{\mathsf T}\mat{W}_h=h\mat{I}_h\). Write \(\mat{U}\) for the resulting block
diagonal matrix and take \(\mat{B}_p\) to be \(\mat{U}\) times the padded basis.
For \(h=2\) the transform sends \((u,v)^{\mathsf T}\) to
\((u+v,u-v)^{\mathsf T}\). Either unit vector thus gives two entries
of absolute value one. For any \(h\) the same observation applies:
the satisfying vector selects a single column of \(\mat{W}_h\) in
each table. All
\(n\) entries have absolute value one, giving length \(n^{1/p}\),
including length one at \(p=\infty\). For every padded vector \(\vv{y}\),
the comparison between the \(p\)-th and quadratic means gives
\[
     \frac{\|\mat{U}\vv{y}\|_p}{n^{1/p}}\ \ge\
     \frac{\|\mat{U}\vv{y}\|_2}{\sqrt n}
     =\frac{\sqrt h\,\|\vv{y}\|_2}{\sqrt{\tau h}}
     =\frac{\|\vv{y}\|_2}{\sqrt\tau}.
\]
At \(p=\infty\) the left side is the largest absolute coordinate.
Thus the ratio to the satisfying length is at least the Euclidean
ratio for every nonzero vector. The new basis is integral and
nonsingular, and the change of dimension costs at most a factor of two.

\paragraph{The Output Radius.}
In the two ranges the satisfying length is \(T^{1/p}\), where
\(T=\tau\) or \(T=n\), respectively. The bounds just proved put
every nonzero vector for an unsatisfiable formula above
\(\tfrac12 n^{\max\{1/p, 1/2\}-2\delta}T^{1/p}\). Here we used \(1/p\le1\)
in the first range and \(m>n/2\) in the second.
To output an integer radius even for real \(p\), fix a rational
\(\theta\) with \(1/p\le\theta\le1/p+\delta\), taking \(\theta=0\)
at \(p=\infty\). The reduction for fixed \(p,\varepsilon\) can
hardwire this rational exponent. Set \(r_p=\lceil T^\theta\rceil\), computable by
integer power comparisons. Since \(1\le T\le n\),
\[
                 T^{1/p}\le r_p\le 2 n^\delta T^{1/p}.
\]
The ratio in the unsatisfiable case is therefore greater than
\(\tfrac14 n^{\max\{1/p, 1/2\}-3\delta}\), which exceeds \(n^{\max\{1/p, 1/2\}-\varepsilon}\)
for all sufficiently large \(n\). The cutoff depends only on the
fixed \(p,\varepsilon\). There is at least one final table for each
original point, so \(m\) grows with the number of evaluation points. For the bounded
initial range decide the formula directly and use the rank-one
instances of Section~\ref{sec:soundness}, also using its NO instance
for an empty clause. All additional matrix and integer operations
take polynomial bit time in the size of the Euclidean construction.
\end{proof}

\section{Minimum Distance over an Arbitrary Field}\label{sec:mdc}

The lattice reduction first wrote a system of integer equations and
then built a square basis that penalized vectors outside its kernel.
For a code we can take the kernel itself. The field \(K\) of code
symbols enters only when we interpret the entries of the equation
matrix. The fields \(\F_p\) and \(\F_q\) used to build the labels,
the projection maps, and the tests are those of Section~\ref{sec:parameters}.
Section~\ref{sec:mdc-recovery} proves the distance gap by keeping the
coefficient of each occupied entry during recovery. Section~\ref{sec:mdc-limit}
gives the algorithm that limits the gap, and Section~\ref{sec:mdc-we}
uses the hardness over large prime fields for witness encryption.

\subsection{Recovering from a Low-Weight Codeword}\label{sec:mdc-recovery}

\begin{proof}[Proof of Theorem~\ref{th:mdc}]
For a rational \(0<\delta<\varepsilon/2\), the construction of
Section~\ref{sec:parameters} with Euclidean exponent loss \(\delta\)
produces the matrix \(\mat H\). Here the output is \(\mat H\) interpreted
over \(K\), together with the threshold \(R=\tau\), the number of final tables. Each column of \(\mat H\)
is an entry in one of those tables. A codeword assigns it a coefficient
in \(K\). The checks set the coefficient of each forbidden entry to zero.
For a comparison, the matrix still adds the coefficients projecting to a
given answer on one side and subtracts those on the other. Only the
arithmetic has changed. For example, three entries of weight one
projecting to the same answer on one side contribute zero over
\(\F_3\) and one over \(\F_2\).

From a satisfying assignment we compute its polynomial labels,
then the circuit wires and the chosen entry in each final table,
as in Section~\ref{sec:basis}. The vector with ones in these entries
and zeros elsewhere is a codeword of weight exactly \(\tau\) in every field.
The witness map is efficient as well. Each polynomial supplied by a satisfying assignment
has at most \((2b+1)^{3b}=(s+2)^{O(1)}\) coefficient slots.
Interpolation and the divisions of Section~\ref{sec:nodes} therefore
take polynomial time, and the forward construction computes just
one label in each table from its polynomial-size description.

\paragraph{Replacing Reduction Mod 2.}
Over the binary field we can mark the nonzero coefficients and use
the parity comparisons of Section~\ref{sec:parities}. Over a general
field two entries with the same image might have coefficients
\(a\) and \(-a\). Keeping their coefficients tells us whether their
sum vanishes. For an array \(u\) of coefficients indexed by labels
and a projection map \(f\), write
\[
       (f_*u)(y)=\sum_{x:f(x)=y}u(x),\qquad
       |u|=|\operatorname{supp}u|,\qquad
       \Delta(u,v)=|u-v|.
\]
Thus \(\Delta\) counts the labels where the two coefficients differ.
These maps compose, and \(f_*(u-v)=f_*u-f_*v\). In particular a pushforward
cannot increase list size or distance. If exactly one member of the
support maps to \(y\), its nonzero coefficient survives at \(y\).
All the collision estimates in Sections~\ref{sec:jets} and
\ref{sec:scollisions} count labels in a support, independently of
their coefficients.

\paragraph{Matching and Recovering Coefficients.}
Recall how Lemma~\ref{th:extensions} extends two short labels to one long
label. We now match two singleton fibers when they agree on the overlap
\emph{and have the same coefficient}. Their extension inherits this
coefficient. For example, over \(\F_3\) two singleton fibers with
coefficients \(1\) and \(2\) disagree even if they project to the same
label. If neither side has a collision, a missing or unequal
coefficient accounts for one discrepancy in the comparison. The
number of unmatched labels on either side is therefore still at most
the two counts of colliding labels plus the comparison error.

When the two matches to a third table reach the same label, they
also reach it with the same coefficient. To see the effect on the
error bound, suppose the first pair yields \(l\) extensions and all
but \(h\) match distinct labels in a third table of list size \(v\).
Subtract the \(l-h\) matching contributions on both sides. At most
\(h\) extensions and \(v-(l-h)\) labels remain, so the distance
is at most \(v-l+2h\), the bound used in Lemma~\ref{th:extensions}.
The averaging step now gives a pair with the same bound on mean error.
To pass to every index, apply the singleton estimate to the
\emph{difference} of the proposed and actual arrays there. Its support
has size at most \(2M\) when each list size is at most \(M\), and a
\(1-\mu\) fraction survives on average. This proves the same
\(64(\mu M+e)\) reconstruction bound and, applied to two arrays of long
labels, the comparison bound~\eqref{eq:separation}.

The rest of the recovery uses these estimates as follows. In
Lemma~\ref{th:alphabet}, deleting an inadmissible entry changes its array at
one label. A predicate is determined by measurements kept in the
smaller table, so a violating label and an admissible label cannot give
the same image on that table. For an update, pushing forward through the two successive maps agrees with pushing forward through their composition. Finally a
restriction cannot increase list size, so the same argument traces a
table of maximum list size back through the updates. These facts give
the original error and list-size loss bounds for each shortening step.
For the polynomial tables, match a unique preimage to its restriction
when their coefficients agree. This again gives a partial bijection,
with the same bound as in Section~\ref{sec:transport}. On either side the number left unmatched
is at most the number of colliding labels in the larger slice plus the
comparison error. Following these matches gives the same line
and plane polynomials. The fitting argument of Section~\ref{sec:fit}
uses their values in \(\F_p(T)\) and has no further use for the
coefficients in \(K\).

\paragraph{The Distance Bound.}
Suppose that a nonzero codeword has Hamming weight at most
\(\tau n^{1-\varepsilon}\). Its largest list size \(M\) then satisfies
\[
             0<M\le \tau n^{1-\varepsilon}
                    \le 4\tau n^{1-2\delta}.
\]
The parameter estimate in \eqref{eq:listsize} now gives
\(8M\le p^{Ld}\le q^A\), so the collision estimates apply at this
list size. All final constraints hold with zero error over \(K\).
Running the weighted recovery just proved through
Section~\ref{sec:soundness} leaves a polynomial table of list size at least
\((1-o(1))M>0\) and error \(O(b^{-30})M\) on every incidence.
The coefficient-preserving version of Lemma~\ref{th:polydecode} proved
above therefore gives a satisfying assignment.
On a NO instance this rules out every nonzero word of weight at most
\(Rn^{1-\varepsilon}\).

For the bounded inputs decided directly in Section~\ref{sec:soundness},
and for an empty clause, use \(R=1\) and a length-two code. The full
space is a YES instance and the repetition code \(\{(a,a)^{\mathsf T}:a\in K\}\)
is a NO instance since \(2>2^{1-\varepsilon}\). The reduction writes
only small integer check entries, even when \(K\) is infinite. If a
generator matrix is required, compute a basis of the kernel over the
prime subfield by elimination. In characteristic zero the minors of
the integer matrix have polynomial bit length. In prime characteristic
\(P\) the computation takes polynomial time also in \(\log P\).
The same basis spans the kernel after extension to \(K\).
If the presentation requires positive dimension, test the kernel
over \(\mathbb Q\) first. A zero rational kernel certifies a NO
formula by completeness. In that case use the length-\(n\) repetition
code with \(R=1\), whose distance \(n\) exceeds \(n^{1-\varepsilon}\)
as \(n\ge2\). Otherwise a rational kernel vector can be scaled to a
primitive integer vector, which stays nonzero in every characteristic.
Thus this test also works simultaneously for all fields.
\end{proof}

\subsection{An Upper Bound on the Hardness Factor}\label{sec:mdc-limit}
\begin{proof}[Proof of Observation~\ref{obs:mdc-optimal}]
Suppose a reduction from \(3\)-SAT gives a gap
\(\gamma(n)=n^{1-o(1)}\) for codes of block length \(n\). We give
the algorithm for any fixed rational \(0<\eta<1\). For all sufficiently
large \(n\), the promised gap satisfies \(\gamma(n)\ge n^{1-\eta}\).

If \(R\ge n^\eta\), every nonzero codeword has weight at most
\(n\le\gamma(n)R\). Thus, on a promised instance, a positive-dimensional
kernel means YES and a zero-dimensional kernel means NO. A single
rank computation distinguishes the two. If \(R<n^\eta\), we try each
subset \(I\) of at most \(R\) columns of \(\mat H\). With all coordinates
outside \(I\) set to zero, the remaining equations have a nonzero
solution exactly when those columns are dependent. This detects any
codeword of weight at most \(R\). Alon, Panigrahy and Yekhanin use a
related enumeration by blocks \cite[Lem.~1]{apy-nearest}; individual
coordinates suffice for the exponent here.

There are at most \(n^{O(R)}=2^{O(n^\eta\log n)}\) rank tests in the
second case, and the finitely many smaller block lengths admit exact
search. For an input formula of bit length \(s\), the reduction has
\(n\le s^c\) for some fixed \(c\). For each \(\delta>0\), a rational
\(\eta<\min\{1,\delta/(2c)\}\) puts the running time, including rank
computations, in \(\mathsf{DTIME}(2^{s^\delta})\). The algorithm does
not need to evaluate the function \(\gamma\).
\end{proof}

\subsection{Witness Encryption from the Code Gap}\label{sec:mdc-we}
\begin{proof}[Proof of Corollary~\ref{cor:mdc-we}]
Barta, Ishai, Ostrovsky and Wu hide a sparse error in a random linear
combination of the parity checks \cite[Constr.~5.13 and Sect.~5.3]{biow-we}.
The recipient uses a codeword to cancel the parity checks. A short
codeword is likely to avoid the error, while a long codeword is likely
to meet a uniform error entry.

For a \(3\)-CNF of bit length \(s\), the sender appends copies of the
tautology \(y\lor\neg y\lor y\) on a fresh variable until the padded
bit length \(S\) first satisfies \(S\ge16s\). Every witness extends with
\(y=0\), and \(S=O(s)\). If the formula contains an empty clause, it is
a NO instance and the sender always outputs the same ciphertext.
The sender samples up to \(S^2\) independent uniform integers in
\([2^S,2^{S+1})\) and takes the first prime \(P\) \cite{aks-prime}.
For large \(S\) the prime number theorem gives a prime fraction of at least
\(1/(2S)\), so these trials fail with probability at most \(e^{-S/2}\)
\cite[Chap.~5]{shoup-number}. All \(S\) repetitions use the same freshly
encoded group of order \(P\). The ciphertext supplies \(P\), the encoding
of its generator \(g\), and access to the group oracle.
Apply Theorem~\ref{th:mdc} over \(\F_P\) with
\(\varepsilon=1/2\), obtaining \(\mat H\) with \(n\) columns,
threshold \(R\), and gap \(\beta=\sqrt n\) for the padded formula.
Each of the \(p^{3b}\) evaluation points has a descendant among the final
tables. Since \(p>b^{48}\) and \(b^b\ge S+2\), we have
\(n\ge p^{3b}>(S+2)^{144}\) for large \(S\).

\paragraph{Encrypting and Reading a Bit.}
The ciphertext contains \(g^{z_i}\) for each coordinate of a column
\(\vv z\in\F_P^n\). For bit one the sender samples \(\vv z\) uniformly.
For bit zero the sender samples one independent uniform coefficient
for each row of \(\mat H\), collects these in \(\vv r\), and sets
\[
                            \vv z=\mat H^{\mathsf T}\vv r+\vv e .
\]
Each coordinate of \(\vv e\) is marked independently with probability
\(\theta=2^{-\lceil\log_2(4R)\rceil}\). The marked coordinates get
independent uniform field elements and all others get zero. Thus
\(1/(8R)\le\theta\le 1/(4R)\).
The sender draws \(\lceil\log_2 P\rceil\) fair bits and accepts the
resulting integer if it is below \(P\). Each attempt succeeds with probability
at least \(1/2\), so \(2S\) attempts per element give a total field-sampling timeout
probability of at most \(S^{O(1)}2^{-2S}\). On any timeout encryption emits a
fixed abort symbol and decryption returns zero. We analyze ideal uniform
draws at fixed \(P\) and add the timeout probability to the bounds.

A witness supplies a nonzero codeword \(\vv v\) of weight at most
\(R\). The recipient computes \(\prod_i(g^{z_i})^{v_i}\) and reads the bit
as zero if and only if the product is the identity. For bit zero the
exponent is \(\vv v^{\mathsf T}\vv e\), since \(\mat H\vv v=\vv 0\).
With probability at least \(1-R\theta\ge3/4\) no marked coordinate
meets the support. For bit one the exponent is uniform and the test
errs with probability \(1/P\). The recipient takes the majority of the
\(S\) independent copies, breaking ties arbitrarily. Hoeffding's inequality
bounds the probability of an incorrect majority by \(e^{-S/8}\).
Including timeouts, the correctness error is at most
\(e^{-S/8}+O(e^{-S/2})\le 2^{-s}\) for large \(s\).

\paragraph{What a Generic Adversary Can Test.}
First fix an affine test \(a+\vv u^{\mathsf T}\vv z=0\) with
\(\vv u\ne\vv 0\). For bit one its probability is \(1/P\). For bit
zero it is also \(1/P\) if \(\mat H\vv u\ne\vv 0\), by uniformity of
\(\vv r\). Otherwise, on a NO instance,
\(\operatorname{wt}(\vv u)>\beta R\). The probability that every
mark misses its support is at most
\((1-\theta)^{\beta R}\le e^{-\beta/8}\). Conditional on any mark
pattern meeting that support, a uniform entry of \(\vv e\) makes the
test uniform. Thus the probability of equality is at most
\[
                              P^{-1}+e^{-\beta/8}.
\]
For a test involving several copies, fix the randomness in all but
one copy with a nonzero coefficient vector. The same bound holds.

To apply this calculation to adaptive queries, first simulate the
group on formal exponents. Represent an exponent by the coefficients
of an affine form over \(\F_P\) in the \(Sn\) published exponents.
Multiplication adds the coefficient vectors and inversion negates them.
The simulator gives each distinct form a random encoding among strings
neither issued nor previously tested invalid, and reuses the encoding for equal forms.
This simulated transcript is independent of the bit
and of all sampled exponents. It agrees with the real transcript
unless distinct forms evaluate equally, or a query guesses a valid
encoding that has not been issued. Use random injective encodings
of length \(3\lceil\log_2 P\rceil\). Write \(Q\) for the number
of queries made by the adversary. For \(Q+Sn+2\ll P\), the
guessing probability is \(O(Q/P^2)\). Among the \(O(Q+Sn+1)\) forms,
each pair with nonconstant difference gives a test bounded above
as just shown, and a nonzero constant difference never vanishes.
A union bound in this common simulation, followed by the sampling
timeout bound, gives distinguishing advantage
\[
            O\!\left((Q+Sn+1)^2\bigl(P^{-1}+e^{-\beta/8}\bigr)\right)
                +O(e^{-S/2}).
\]
For \(Q\le2^s\), we have \(Q+Sn+1=O(2^s)\) since \(n=S^{O(1)}\).
Both \(P^{-1}\) and \(e^{-\beta/8}\) are at most \(2^{-S}\) for large
\(s\), since \(P>2^S\) and \(\beta>(S+2)^{72}\). Thus the advantage is
\(O(2^{2s-S}+e^{-S/2})\le2^{-s}\). Encryption and decryption take polynomial time.
For a general \(\NP\) relation, the computation-tableau reduction to
\(3\)-SAT converts a witness for an instance \(x\) into a satisfying
assignment in polynomial time. With a separate security parameter
\(\lambda\), pad this formula with tautologies to bit length
\(s\ge\max\{|x|,\lambda\}\). Its length is polynomial in
\(|x|+\lambda\), and the query and advantage bounds apply in particular
with \(\lambda\) in place of \(s\).
\end{proof}

\newpage
\printbibliography[title={References}]
\end{document}